\documentclass[11pt,a4paper]{article}
\usepackage[a4paper,margin=2.5cm]{geometry}
\usepackage{iftex}
\ifLuaTeX
  \usepackage{fontspec}
  \IfFontExistsTF{Noto Sans}{\setmainfont{Noto Sans}}{}
\else
  \usepackage[T1]{fontenc}
  \usepackage{lmodern}
\fi
\usepackage{microtype}
\usepackage{amsmath,amssymb,amsthm,mathtools}
\usepackage{xcolor,tikz}
\definecolor{tocblue}{RGB}{24,24,138}
\definecolor{loopred}{RGB}{168,53,43}
\usepackage[noadjust]{cite}
\usepackage[hidelinks,bookmarksnumbered=true]{hyperref}
\hypersetup{pdftitle={Strong additivity of minimum output von Neumann entropy for all qubit-input channels},
  pdfsubject={Quantum information theory},pdfauthor={Guocheng Zhen, Xin Wang}}
\newtheorem{theorem}{Theorem}
\newtheorem{corollary}[theorem]{Corollary}
\newtheorem{lemma}{Lemma}
\theoremstyle{remark}

\DeclareMathOperator{\Tr}{Tr}
\DeclareMathOperator{\rank}{rank}
\DeclareMathOperator{\supp}{supp}
\DeclareMathOperator{\diag}{diag}
\DeclareMathOperator{\SR}{SR}
\DeclareMathOperator{\ran}{ran}
\newcommand{\C}{\mathbb C}
\newcommand{\R}{\mathbb R}
\newcommand{\ii}{\mathrm i}
\newcommand{\dd}{\,\mathrm d}
\newcommand{\trans}{\mathsf T}
\newcommand{\ket}[1]{\lvert #1\rangle}
\newcommand{\proj}[1]{\lvert #1\rangle\!\langle #1\rvert}
\newcommand{\Smin}{S_{\min}}
\newcommand{\EF}{E_{\mathrm F}}
\newcommand{\EC}{E_{\mathrm C}}
\newcommand{\cost}{\mathsf C}
\newcommand{\K}{\mathcal K}
\newcommand{\A}{\mathcal A}
\newcommand{\T}{\mathcal T}
\newcommand{\sE}{\mathcal E}
\newcommand{\Om}{\mathcal U}
\newcommand{\Ls}{\mathcal L}
\newcommand{\ip}[2]{\langle #1,#2\rangle}
\newcommand{\hs}[1]{\lVert #1\rVert_2}
\newcommand{\op}[1]{\lVert #1\rVert}
\newcommand{\trn}[1]{\lVert #1\rVert_1}
\newcommand{\ent}[1]{S\left[#1\right]}
\newcommand{\Arxiv}[1]{\href{https://arxiv.org/abs/#1}{arXiv:#1}}

\allowdisplaybreaks[2]
\title{\Large\textbf{Strong additivity of minimum output von Neumann\\[2pt]
entropy for all qubit-input channels}}
\author{%
  Guocheng Zhen\textsuperscript{1}\enspace and\enspace
  Xin Wang\textsuperscript{1,2}\thanks{Corresponding author, Xin Wang. \href{mailto:felixxinwang@hkust-gz.edu.cn}{\texttt{felixxinwang@hkust-gz.edu.cn}}}\\[0.75em]
  {\footnotesize\itshape $^{1}$\,Thrust of Artificial Intelligence, Information Hub,}\\
  {\footnotesize\itshape The Hong Kong University of Science and Technology (Guangzhou), Guangdong 511453, China}\\[0.25em]
  {\footnotesize\itshape $^{2}$\,QudeLeap Research, Guangzhou 510220, China}%
}
\date{\vspace{-2ex}}

\begin{document}
\maketitle

\begin{abstract}
We prove strong superadditivity of the entanglement of formation
whenever one bipartite marginal has rank at most two, with no
restriction on either local dimension. The same conclusion holds
if every vector in its support has Schmidt rank at most two,
regardless of the marginal's rank. Moreover, we derive three consequences.
First, the minimum output von Neumann entropy is strongly additive
for all qubit-input channels and all channels whose output has
rank at most two on every pure input. Thus, each channel in an
additivity counterexample must have input, output, and environment
dimensions of at least three, and any violating pure input must
have Schmidt rank at least three.
Second, for every bipartite state satisfying either condition,
including every rank-two state, entanglement cost equals
entanglement of formation. Both quantities are additive with
any partner state.
Finally, for both classes of channels, classical capacity equals
the single-use Holevo capacity. Both capacities are strongly additive.
\end{abstract}

\section{Introduction}\label{sec:intro}

Throughout this paper, all Hilbert spaces are finite-dimensional and complex. All logarithms are natural. For a quantum channel \(\Phi\), the minimum output von Neumann entropy is
\begin{equation}\label{eq:min}
 \Smin(\Phi)=\min_\rho S(\Phi(\rho))
  =\min_{\|x\|=1}S\bigl(\Phi(\proj{x})\bigr),
\end{equation}
where \(S(\rho)=-\Tr\rho\log\rho\) with \(0\log 0=0\). The minimum is over all input
states \(\rho\), and concavity of \(S\) ensures that a pure input
attains it.
For two channels \(\Phi\) and \(\Psi\), a product of minimizing
inputs gives
\[
 \Smin(\Phi\otimes\Psi)\le \Smin(\Phi)+\Smin(\Psi).
\]
The additivity problem asks whether equality always holds.
We call \(\Phi\) \emph{strongly additive} if equality holds for
every partner channel \(\Psi\). By~\eqref{eq:min}, additivity fails
precisely when some entangled pure input \(\xi\) satisfies
\begin{equation}\label{eq:gap}
 S\bigl((\Phi\otimes\Psi)(\proj{\xi})\bigr)
 <\Smin(\Phi)+\Smin(\Psi).
\end{equation}
Shor~\cite{Shor} proved that universal additivity of the minimum
output entropy is equivalent to each of three other conjectures---additivity
of the Holevo capacity, additivity of the entanglement of formation,
and strong superadditivity of the entanglement of formation.
In particular, if the minimum output entropy were additive for every
pair of channels, entangling inputs across channel uses could never
increase the rate of classical communication.

Hastings~\cite{Hastings} disproved the conjecture by showing that
a high-dimensional random mixed-unitary channel and its complex
conjugate can satisfy~\eqref{eq:gap}. His proof relied on random
unitaries. To remove this randomness, Lovitz and Wu~\cite{LW}
and Zhen et al.~\cite{ZZCW} developed deterministic algorithms
based on permutations that produce counterexamples in sufficiently
large dimensions. Subsequent work gave closed-form counterexamples
for \(p=1\)~\cite{SG,CLWexplicit,ZCWgap}, but the input dimensions
remained very large. Wu~\cite{WuCode} then used a stabilizer code
to reduce the input size to \(50\) qubits.

It is then natural to ask how small the input and output dimensions
of a counterexample can be. Recent constructions show that five
qubits per input and output register suffice, even for two uses of
the same channel~\cite{Fang,CLW}. For qubit-to-qubit channels,
both the Holevo capacity and the minimum output von Neumann entropy
are strongly additive~\cite{Kitamura,WuComm,Wu}. More generally,
a qubit output alone guarantees strong additivity of the minimum
output entropy, regardless of the input dimension~\cite{Goel,AF}.
To our knowledge, the corresponding question for channels with
a qubit \emph{input} and arbitrary output dimension has remained open.

In this article, we establish a general criterion for strong
superadditivity of the entanglement of formation
(Theorem~\ref{thm:main}). It suffices that one bipartite marginal
have rank at most two or that every vector in its support have
Schmidt rank at most two. Neither condition requires a bound on
the local dimensions. Moreover, we derive three consequences.
First, we prove strong additivity of the minimum output von Neumann
entropy for all qubit-input channels and for all channels whose
output has rank at most two on every pure input
(Corollary~\ref{cor:moe}).
Thus each channel in a counterexample must have input, output, and
environment dimensions of at least three, and any violating pure
input must have Schmidt rank at least three.
Second, for every bipartite state satisfying either rank condition,
including every rank-two state, entanglement cost equals entanglement
of formation. Both quantities are additive with any partner state
(Corollaries~\ref{cor:ef} and~\ref{cor:ec}).
Finally, for both classes of channels, the classical capacity equals
the single-use Holevo capacity, and both capacities are strongly
additive (Corollary~\ref{cor:holevo}).

\section{Strong superadditivity under two rank conditions}\label{sec:theorem}

Let \(\rho_{BE}\) be a bipartite state with support
\(K=\supp\rho_{BE}\subseteq B\otimes E\). We denote the rank of
\(\rho_{BE}\) by \(r(K)\) and the maximum Schmidt rank of a vector
in \(K\) by \(u(K)\). Thus
\begin{equation}\label{eq:ranks}
 r(K)=\rank\rho_{BE}=\dim K,\qquad
 u(K)=\max_{0\ne x\in K}\SR_{B:E}(x).
\end{equation}
Here \(\SR_{B:E}(x)\) denotes the Schmidt rank of \(x\) across
the bipartition \(B:E\).
In fixed orthonormal bases of \(B\) and \(E\), we identify each
vector \(x=\sum_{i,j}X_{ij}\ket{i}_B\ket{j}_E\) with its coefficient
matrix \(X\). Then \(\Tr_E\proj{x}=XX^*\) and
\(\SR_{B:E}(x)=\rank X\).

The entanglement of formation of \(\rho_{BE}\) is given by the
convex roof~\cite{BDSW}
\begin{equation}\label{eq:roof}
 \EF(B:E)_\rho
 =\min_{\rho_{BE}=\sum_j t_j\proj{x_j}}
  \sum_j t_j S\bigl(\Tr_E\proj{x_j}\bigr),
\end{equation}
where the minimum runs over all pure-state ensembles of \(\rho_{BE}\).
For a four-party state \(\omega\), we write \(\EF(B:E)_\omega\)
and \(\EF(D:F)_\omega\) for the entanglement of formation of the
marginals \(\omega_{BE}\) and \(\omega_{DF}\), respectively.
Our main theorem shows that strong superadditivity holds as soon
as either rank in~\eqref{eq:ranks} is at most two for one of
the two marginals.

\begin{theorem}[Strong superadditivity]\label{thm:main}
Let \(\omega\) be a state on \(B\otimes E\otimes D\otimes F\) and set \(K=\supp\omega_{BE}\).
Suppose at least one of the following conditions holds.
\begin{description}
 \item[\textup{(1A)}] The marginal state \(\omega_{BE}\) has rank at most two, i.e., \(r(K)\le 2\).
 \item[\textup{(1B)}] Every vector in \(K\) has Schmidt rank at most two, i.e., \(u(K)\le 2\).
\end{description}
Then the entanglement of formation satisfies
\begin{equation}\label{eq:ssa}
 \EF(BD:EF)_\omega \ge \EF(B:E)_\omega + \EF(D:F)_\omega.
\end{equation}
\end{theorem}

The pairs may be correlated. Part~\textup{(1A)} only restricts
the \emph{joint} rank of \(BE\). There is no bound on the ranks
of the two local states or on the dimensions of \(D,F\).

Part~\textup{(1B)} unifies and strictly extends two previously
known sufficient conditions for~\eqref{eq:ssa}. The first concerns
the local dimensions. Dong et al.~\cite{DSYAW} and Lin~\cite{Lin}
proved~\eqref{eq:ssa} for two qubits. The results of
Goel~\cite[Theorem~1.1]{Goel} and of Adesso and
Fang~\cite[Theorem~1]{AF} cover a qubit paired with a system of
arbitrary dimension. In both settings, every vector in
\(B\otimes E\) has Schmidt rank at most two, so \(u(K)\le2\).
The second condition concerns the structure of \(K\).
Tang et al.~\cite[Theorem~4.1]{Tang} proved~\eqref{eq:ssa} when,
in suitable local bases, all matrices in \(K\) vanish outside the
union of one fixed row and one fixed column. Each such matrix is
a sum of two matrices of rank at most one, so again \(u(K)\le2\).

To see that the extension is strict, consider \(K=\Lambda\A_3\),
where \(\A_3\) is the space of \(3\times3\) skew-symmetric matrices
and \(\Lambda\) is a positive diagonal matrix. Both local supports
have dimension three, yet every nonzero matrix in \(K\) has rank
two. This rules out the second condition as well, since every
three-dimensional space of \(3\times3\) matrices supported on one
row and one column contains a rank-one matrix
(see Section~\ref{sec:scope}). Thus \(u(K)=2\) while \(r(K)=3\),
so only part~\textup{(1B)} applies. Using the classification of
matrix spaces of bounded rank~\cite{Atkinson,Pazzis}, we show
in Lemma~\ref{lem:class} that, after restriction to the local
supports and up to local unitaries, this family exhausts the
remaining cases. We prove~\eqref{eq:ssa} for every such \(\Lambda\).

Section~\ref{sec:idea} outlines the key estimates for
\textup{(1A)} and for the remaining case of \textup{(1B)}.
The complete proof of Theorem~\ref{thm:main} appears in the
Supplemental Material.

\section{Dimensional lower bounds for additivity counterexamples}\label{sec:channels}

Let \(V\colon A\to B\otimes E\) and \(W\colon A'\to D\otimes F\)
be Stinespring isometries~\cite{Stinespring} for the channels
\(\Phi\) and \(\Psi\), respectively, so that
\(\Phi(\rho)=\Tr_E(V\rho V^*)\) and \(\Psi(\sigma)=\Tr_F(W\sigma W^*)\).
The largest output rank of \(\Phi\) on a pure input is
\[
 \nu(\Phi)=\max_{\|x\|=1}\rank\Phi(\proj{x})=u(VA).
\]
For a joint pure input \(\xi\in A\otimes A'\), let \(X\subseteq A\)
and \(X'\subseteq A'\) be the spans of its left and right Schmidt
vectors with nonzero Schmidt coefficients, respectively.

\begin{corollary}[Minimum output entropy]\label{cor:moe}
If \(\dim A\le 2\) or \(\nu(\Phi)\le 2\), then for every quantum channel \(\Psi\),
\begin{equation}\label{eq:moe}
 \Smin(\Phi\otimes\Psi)=\Smin(\Phi)+\Smin(\Psi).
\end{equation}
More precisely, every pure unit input \(\xi\in A\otimes A'\) satisfying~\eqref{eq:gap} must obey
\begin{equation}\label{eq:necessary}
 \dim X=\dim X'\ge 3,\qquad u(VX)\ge 3,\qquad u(WX')\ge 3.
\end{equation}
In particular, each channel in a counterexample must have input, output, and environment dimensions at least three.
\end{corollary}

\begin{proof}
Applying \(V\otimes W\) to the Schmidt decomposition of \(\xi\) gives
\[
 \xi=\sum_{i=1}^r\sqrt{p_i}\,x_i\otimes y_i,\qquad
 \zeta=(V\otimes W)\xi
      =\sum_{i=1}^r\sqrt{p_i}\,Vx_i\otimes Wy_i,\qquad p_i>0.
\]
The unit vector \(\zeta\) describes the two outputs \(B,D\) and
their respective environments \(E,F\). Let \(\omega=\proj{\zeta}\)
be the density operator of this four-party pure state. We also
write \(\zeta_{BE}\) for \(\omega_{BE}\), and similarly for the
other reduced states.

Since \(V\) and \(W\) are isometries, the second sum is a Schmidt
decomposition across \(BE:DF\). Hence
\[
 K=\supp\omega_{BE}=VX,\qquad \supp\omega_{DF}=WX',\qquad
 r(K)=\SR_{BE:DF}(\zeta)=r.
\]
Across \(BD:EF\), purity gives
\[
 \EF(BD:EF)_\omega=S(\omega_{BD}),\qquad
 \omega_{BD}=(\Phi\otimes\Psi)(\proj{\xi}).
\]
If \(r\le2\), use
part~\textup{(1A)} of Theorem~\ref{thm:main}. If \(u(VX)\le2\)
or \(u(WX')\le2\), use part~\textup{(1B)} on the appropriate pair.
In each case,
\[
 S(\omega_{BD})\ge\EF(B:E)_\omega+\EF(D:F)_\omega
        \ge\Smin(\Phi)+\Smin(\Psi).
\]
For the second inequality, every vector of positive weight in an
ensemble of \(\omega_{BE}\) belongs to \(VX\). Such a vector is \(Vx\)
for a unit input \(x\in X\) and has entropy \(S(\Phi(\proj{x}))\)
on \(B\). The same argument applies to \(WX'\).

This proves~\eqref{eq:necessary}. Product minimizers give the reverse
inequality in~\eqref{eq:moe}. Finally \(u(VX)\le\min\{\dim B,\dim E\}\)
even for a minimal dilation, and likewise for \(W\).
\end{proof}

\section{Consequences for entanglement cost and classical capacity}\label{sec:cor}

We now use Theorem~\ref{thm:main} to show that entanglement cost equals
entanglement of formation under either rank condition. For the corresponding
channels, classical capacity equals the single-use Holevo capacity.

\subsection{Entanglement of formation and entanglement cost}

Applying Theorem~\ref{thm:main} to the product state
\(\rho_{BE}\otimes\sigma_{DF}\) yields strong additivity of the
entanglement of formation whenever \(\rho_{BE}\) satisfies either
rank condition.

\begin{corollary}[Entanglement of formation]\label{cor:ef}
If a bipartite state \(\rho\) satisfies~\textup{(1A)} or~\textup{(1B)}, then for every bipartite state \(\sigma\),
\begin{equation}\label{eq:ef}
 \EF(\rho\otimes\sigma)=\EF(\rho)+\EF(\sigma).
\end{equation}
\end{corollary}

\begin{proof}
Products of optimal ensembles for \(\rho\) and \(\sigma\) provide the upper bound, while applying~\eqref{eq:ssa} to \(\omega=\rho\otimes\sigma\) gives the matching lower bound.
\end{proof}

Hayden et al.~\cite{HHT} showed that the entanglement cost is the
regularized entanglement of formation,
\[
 \EC(\rho)=\lim_{n\to\infty}\frac{\EF(\rho^{\otimes n})}{n}.
\]
Here the cost is measured in nats per copy. Dividing by \(\log 2\)
gives the cost in ebits. Recent work~\cite{Schmitt,MRS,Wyderka,PG,Lami}
shows that correlations between \(BE\) and \(DF\) cannot lower the
entanglement cost below that of the product of the two marginals.
For any four-party state \(\omega\),
\begin{equation}\label{eq:costproduct}
 \EC(BD:EF)_\omega\ge\EC(\omega_{BE}\otimes\omega_{DF}).
\end{equation}
Jinzhao Wang~\cite[Theorem~1]{WangCost} reports examples in which
the right-hand side of~\eqref{eq:costproduct} is strictly less than
\(\EC(\omega_{BE})+\EC(\omega_{DF})\). We show that if \(\omega_{BE}\)
satisfies either rank condition, the product cost equals the sum
of the individual costs, with \(\EC(\omega_{BE})=\EF(\omega_{BE})\).
The key is to apply Theorem~\ref{thm:main} to one copy at a time
before taking the limit.

\begin{corollary}[Entanglement cost]\label{cor:ec}
For \(\rho\) and \(\sigma\) as in Corollary~\ref{cor:ef},
\begin{equation}\label{eq:ec}
 \EC(\rho)=\EF(\rho),\qquad
 \EC(\rho\otimes\sigma)=\EF(\rho)+\EC(\sigma).
\end{equation}
Moreover, every four-party state \(\omega\) with marginal \(\omega_{BE}=\rho\) satisfies
\[
 \EC(BD:EF)_\omega\ge\EF(\rho)+\EC(D:F)_\omega.
\]
\end{corollary}

\begin{proof}
Let \(\rho=\omega_{BE}\) satisfy \textup{(1A)} or \textup{(1B)}
and put \(\sigma=\omega_{DF}\). Fix \(n\ge1\). If we trace out
\(BE\) from \(k\) of the \(n\) copies of \(\omega\), the remaining
state has entanglement of formation
\[
 F_k=\EF\bigl(\omega^{\otimes(n-k)}\otimes\sigma^{\otimes k}\bigr),
 \qquad 0\le k\le n,
\]
where one party holds all remaining \(B,D\) systems and the other
holds all remaining \(E,F\) systems.

For \(k<n\), choose \(BE\) in one of the remaining copies of
\(\omega\). Its marginal is \(\rho\). Tracing out this pair leaves
the state defining \(F_{k+1}\). Theorem~\ref{thm:main} therefore gives
\(F_k\ge\EF(\rho)+F_{k+1}\). The rank condition is used only
on a single copy of \(\rho\). Summing over \(k\) gives
\[
 \EF\bigl(\omega^{\otimes n}\bigr)
 \ge n\EF(\rho)+\EF\bigl(\sigma^{\otimes n}\bigr).
\]
Dividing by \(n\) and taking the limit proves the bound for
correlated pairs.

For \(\omega=\rho\otimes\sigma\), Corollary~\ref{cor:ef} gives
equality at every step. The same limit gives the product formula
in~\eqref{eq:ec}. Taking \(\sigma\) on one-dimensional systems
then gives \(\EC(\rho)=\EF(\rho)\).
\end{proof}

\subsection{Holevo information and classical capacity}

Let \(\mathcal{E}=\{t_j,\sigma_j\}_j\) be an input ensemble for
\(\Phi\) with average state \(\tau=\sum_j t_j\sigma_j\).
The Holevo information of the output ensemble is
\[
 \chi(\Phi,\mathcal{E})=S(\Phi(\tau))-\sum_j t_j S(\Phi(\sigma_j)).
\]
We write \(\chi_\Phi(\tau)\) for the maximum of \(\chi(\Phi,\mathcal{E})\)
over all input ensembles with average \(\tau\). Maximizing over
\(\tau\) gives the single-use Holevo capacity
\(\chi(\Phi)=\max_\tau\chi_\Phi(\tau)\).
The unassisted classical capacity \(C(\Phi)\) is the supremum of
rates at which classical information can be transmitted over
independent uses of \(\Phi\) with vanishing decoding error.
By the Holevo--Schumacher--Westmoreland coding theorem~\cite{Holevo,SW},
\[
 C(\Phi)=\lim_{n\to\infty}\frac{\chi(\Phi^{\otimes n})}{n}.
\]

To relate \(\chi_\Phi(\tau)\) to entanglement of formation, fix
\(\tau\) and set \(\rho_{BE}=V\tau V^*\), so that \(\rho_B=\Phi(\tau)\).
By concavity of entropy, refining each signal state into pure states
cannot decrease the Holevo information. The isometry \(V\) maps
pure-state ensembles of \(\tau\) bijectively onto those of \(\rho_{BE}\).
Thus the minimum average output entropy at fixed \(\tau\) is precisely
the convex roof in~\eqref{eq:roof}, giving the MSW identity~\cite{MSW}
\begin{equation}\label{eq:msw}
 \chi_\Phi(\tau)=S(\rho_B)-\EF(B:E)_\rho.
\end{equation}
For a product channel, subadditivity of entropy bounds the first
term from above, while Theorem~\ref{thm:main} bounds the entanglement
of formation from below under either rank condition. Combining
these bounds gives the following inequality at fixed average input.

\begin{corollary}[Classical communication]\label{cor:holevo}
Let \(\tau_{AA'}\) be a joint average input for \(\Phi\otimes\Psi\), and set \(X=\supp\tau_A\). If \(\dim X\le 2\) or \(u(VX)\le 2\), then
\begin{equation}\label{eq:fixed}
 \chi_{\Phi\otimes\Psi}(\tau_{AA'})
 \le\chi_\Phi(\tau_A)+\chi_\Psi(\tau_{A'}).
\end{equation}
If \(\dim A\le 2\) or \(\nu(\Phi)\le 2\), then~\eqref{eq:fixed} holds for all average inputs and every partner channel \(\Psi\), and consequently
\begin{align}
 \chi(\Phi\otimes\Psi)&=\chi(\Phi)+\chi(\Psi),\label{eq:chi}\\
 C(\Phi)&=\chi(\Phi),\qquad
 C(\Phi\otimes\Psi)=\chi(\Phi)+C(\Psi).\label{eq:cap}
\end{align}
\end{corollary}

\begin{proof}
Set \(\omega=(V\otimes W)\tau_{AA'}(V\otimes W)^*\). Since \(\supp\omega_{BE}=VX\), the hypothesis permits applying~\eqref{eq:ssa}. Using~\eqref{eq:msw} for \(\Phi\otimes\Psi\) and for each individual channel gives
\begin{align*}
 \chi_{\Phi\otimes\Psi}(\tau_{AA'})
 &=S(\omega_{BD})-\EF(BD:EF)_\omega\\
 &\le\chi_\Phi(\tau_A)+\chi_\Psi(\tau_{A'})-I(B:D)_\omega,
\end{align*}
where \(I(B:D)_\omega=S(\omega_B)+S(\omega_D)-S(\omega_{BD})\ge0\).
This proves~\eqref{eq:fixed}. Under either condition on the channel,
it holds for all averages and partners. Maximizing and using product
ensembles for the reverse bound gives~\eqref{eq:chi}.
Applying~\eqref{eq:chi} to one copy of \(\Phi\) at a time gives
\[
 \chi\bigl((\Phi\otimes\Psi)^{\otimes n}\bigr)
 =n\chi(\Phi)+\chi(\Psi^{\otimes n}).
\]
Divide by \(n\) and take the limit. A one-dimensional partner gives
\(C(\Phi)=\chi(\Phi)\).
\end{proof}

Corollary~\ref{cor:holevo} unifies and extends earlier capacity
results for qubit-to-qubit channels~\cite{Kitamura,WuComm},
channels with a qubit output or environment~\cite{Goel,AF}, and
channels whose Stinespring ranges are supported on the union of
one fixed row and one fixed column~\cite[Corollary~5.1]{Tang}.
All three classes satisfy \(\nu(\Phi)\le2\).
Two related results use different hypotheses.
For a full-rank maximizer \(\tau\) of \(\chi_\Phi\),
Das~\cite[Theorem~1]{Das} proved that \(C(\Phi)=\chi(\Phi)\)
if and only if \(\EC(V\tau V^*)=\EF(V\tau V^*)\).
Zhang and Fang~\cite[Theorem~1.1, Eq.~(4b)]{ZF} established
strong Holevo additivity for low-noise channels.
Our bound~\eqref{eq:fixed} holds whenever \(\dim X\le2\) or
\(u(VX)\le2\), without requiring an optimal average input
or a low-noise channel.

\section{Overview of the proof of Theorem~\ref{thm:main}}\label{sec:idea}

In this section, we sketch the proof of both parts of
Theorem~\ref{thm:main}. The full proof appears in the
Supplemental Material.
It suffices to prove~\eqref{eq:ssa} for a pure state \(\zeta\).
Indeed, each pure state in an optimal ensemble for \(BD:EF\)
inherits the support bound on \(BE\). We can then average and
use convexity on each pair (Section~\ref{sup:reduction}).
Let \(Z\) be the coefficient matrix of \(\zeta\) across \(BD:EF\).
For a nonzero matrix \(Y\) put
\(\hs{Y}^2=\Tr(Y^*Y)\) and \(\ent{Y}=S(YY^*/\hs{Y}^2)\).
We seek a lower bound on \(\ent{Z}\) that accounts for both pairs.

\paragraph{Proof sketch for Part~(1A)}
When \(r(K)=2\), choose any orthonormal basis \(\{K_0,K_1\}\) of \(K\) and expand
\begin{equation}\label{eq:two}
 Z=K_0\otimes Y_0+K_1\otimes Y_1,\qquad
 p_i=\hs{Y_i}^2,\qquad p_0+p_1=1.
\end{equation}
Measuring \(BE\) in this basis induces the pure-state ensemble \(\{p_i,Y_i/\sqrt{p_i}\}\) for \(\zeta_{DF}\). We prove the strengthened inequality
\begin{equation}\label{eq:retain}
 \ent{Z}\ge\EF(B:E)_\zeta+p_0\ent{Y_0}+p_1\ent{Y_1}.
\end{equation}
The last two terms give the average for the chosen measurement.
This average can exceed \(\EF(D:F)_\zeta\), and the bound holds in
every orthonormal basis of \(K\). In fact,~\eqref{eq:kl} retains
a relative entropy term in the convex roof for the first pair.
The example following~\eqref{eq:kl} shows that this can improve
the bound by \(\log 2\). With three terms the analogue of~\eqref{eq:retain}
can fail even when~\eqref{eq:ssa} holds (Section~\ref{sup:three}).

\paragraph{A channel interpretation.}
Let \(\Phi\) have a qubit input \(A\). For a state \(\tau_{AD}\)
write \(\tau_{ii}={}_A\langle i|\tau_{AD}|i\rangle_A\) and
\(p_i=\Tr\tau_{ii}\). Purify \(\tau_{AD}\) on \(ADF\) and apply
\(V\) to \(A\). If \(\tau_A\) has rank two, we can use
\(K_i=V\ket{i}\) in~\eqref{eq:retain}. The unnormalized state on
\(D\) in branch \(i\) is \(\tau_{ii}\), so
\[
 S\bigl((\Phi\otimes{\rm id}_D)(\tau_{AD})\bigr)
 \ge \EF(B:E)_{V\tau_A V^*}
       +\sum_{i:p_i>0}p_i S(\tau_{ii}/p_i).
\]
For rank-one \(\tau_A\) the input is a product and equality holds.
Replacing the first term by \(\Smin(\Phi)\) gives the bound
King~\cite[Eq.~(20)]{King} proposed for qubit-to-qubit channels
as the derivative at \(p=1\) of a conjectured norm inequality.
Here the output dimension is arbitrary and the first term takes
the actual input marginal into account.

Audenaert~\cite[Secs.~3--4]{Aud} formulated the norm question
for arbitrary output dimension and showed that a stronger bound
which varies only a phase can fail. In Lemma~\ref{lem:scalar}(i)
we vary both amplitudes and phases. An arbitrary Hermitian
\(2\times2\) matrix \(\cost\) tracks both the probabilities and the
overlap \(\Tr(Y_1^*Y_0)\). Our estimate concerns entropy at \(p=1\).

\paragraph{Proof sketch for Part~(1B)}
After the known cases~\cite{Goel,AF,Tang}, Lemma~\ref{lem:class}
leaves only supports of the form
\[
 K=\left\{\begin{pmatrix}
  0 & d_1 a & -d_1 c\\
 -d_2 a & 0 & d_2 b\\
  d_3 c & -d_3 b & 0
 \end{pmatrix} : a,b,c\in\C\right\},\qquad d_1,d_2,d_3>0,
\]
where the row factors are fixed. Now \(Z\) has six off-diagonal
blocks. We replace them by their Hilbert--Schmidt norms, with signs
chosen as in~\eqref{eq:filtered} so that the resulting matrix \(L\)
belongs to \(K\). Lemma~\ref{lem:six} bounds \(\ent{Z}\) below by
\(\ent{L}\) plus the weighted mean entropy within the blocks.
To prove this bound we vary the phases of a \(3\times3\) Gram
matrix. The resulting estimate on skew-symmetric matrices
gives the column inequality~\eqref{eq:column}.

\begin{figure}[!ht]
\centering
\begin{tikzpicture}[x=1cm,y=.78cm,thick,
 row/.style={circle,fill=tocblue!7,draw=tocblue,minimum size=6.6mm,inner sep=1pt},
 col/.style={rectangle,fill=black!4,draw=black!80,minimum size=6.4mm,inner sep=1pt},
 omit/.style={dashed,loopred,line width=.95pt},
 every node/.style={font=\small}]
 \node[row] (r) at (0,0) {\(R\)};
 \node[col] (c) at (3.35,0) {\(C\)};
 \draw (r) to[bend left=42] node[above=2pt] {\(Y_0\)} (c);
 \draw[omit] (r) to[bend right=42] node[below=2pt] {\(Y_1\)} (c);
 \begin{scope}[shift={(8.6,0)}]
 \node[row] (a) at (-1.05,1.05) {\(R_1\)};
 \node[col] (b) at ( 1.05,1.05) {\(C_2\)};
 \node[row] (c3) at (2.10,0) {\(R_3\)};
 \node[col] (d) at ( 1.05,-1.05) {\(C_1\)};
 \node[row] (e) at (-1.05,-1.05) {\(R_2\)};
 \node[col] (f) at (-2.10,0) {\(C_3\)};
 \draw (a) --node[above] {\(12\)} (b) --node[above right] {\(32\)} (c3)
       --node[below right] {\(31\)} (d);
 \draw[omit] (d) --node[below] {\(21\)} (e);
 \draw (e) --node[below left] {\(23\)} (f) --node[above left] {\(13\)} (a);
 \end{scope}
\end{tikzpicture}
\caption{Circles represent rows and squares represent columns.
The left graph has two parallel edges for \(Y_0,Y_1\).
The right graph has an edge for each block \(Z_{ij}\) with \(i\ne j\).
Deleting the dashed edge leaves a tree in either graph.
In the related graph \(\mathcal H\) of Section~\ref{sup:setup},
the blocks themselves are the vertices.}
\label{fig:cycle}
\end{figure}
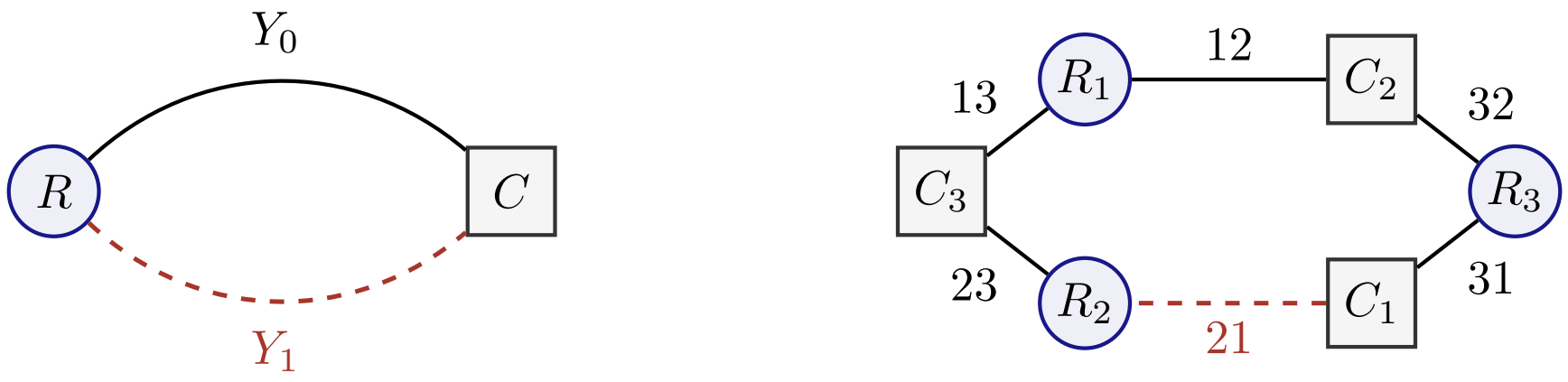

\paragraph{What do the proofs share?}
In both parts of Lemma~\ref{lem:scalar}, blocks in one row must use
the same left basis and blocks in one column the same right basis.
Each graph in Fig.~\ref{fig:cycle} has just one cycle. This lets
us adapt the two-copy variations and Fourier analysis of Adesso
and Fang~\cite[Apps.~D--G]{AF} to the two tensor terms in
\eqref{eq:two} and to the six blocks in~\eqref{eq:six}.

\section{Discussion}\label{sec:scope}

We give two examples to show that the rank conditions in
Theorem~\ref{thm:main} are independent. The second example also
shows that part~\textup{(1B)} strictly extends the earlier sufficient
conditions for strong superadditivity discussed in
Section~\ref{sec:theorem}. We conclude with an open problem on
whether the lower bounds on input and output dimensions in
Corollary~\ref{cor:moe} can be attained simultaneously.

\subsection{Independence of the two rank conditions}

In both examples, \(B\) and \(E\) are qutrits and \(\rho_{BE}\) is
the normalized projector onto a subspace \(K\subseteq B\otimes E\)
with full local supports. We write \(E_{ij}\) for the matrix units.

\paragraph{Example 1.}
Let \(K\) be spanned by the two orthonormal matrices
\[
 K_0=I_3/\sqrt{3},\qquad K_1=T=(E_{12}+E_{13}+E_{23})/\sqrt{3}.
\]
Since \(K_0\) is invertible, \(K\) contains a vector of Schmidt
rank three. Thus \((r(K),u(K))=(2,3)\), and only
\textup{(1A)} applies.

\paragraph{Example 2.}
Let \(\A_3\) be the space of skew-symmetric \(3\times3\) matrices
and set \(\Lambda=\diag(1,2,3)\). The space \(K=\Lambda\A_3\)
has an orthonormal basis
\[
 K_{ij}=\frac{\Lambda(E_{ij}-E_{ji})}{\sqrt{i^2+j^2}},
 \qquad 1\le i<j\le3 .
\]
Every nonzero matrix in \(\A_3\) has rank two, and multiplication
by \(\Lambda\) preserves rank. Thus \((r(K),u(K))=(3,2)\), and
only \textup{(1B)} applies.

\subsection{Comparison with previous results}

\paragraph{Strong superadditivity.}
Example~2 lies outside both classes discussed in
Section~\ref{sec:theorem}. Both local supports have dimension
three, so the results for a qubit paired with an arbitrary
system~\cite{Goel,AF} do not apply. To see why the condition of
Tang et al.~\cite[Theorem~4.1]{Tang} also fails, consider any
three-dimensional space of \(3\times3\) matrices supported on the
union of one fixed row and one fixed column. Setting the two entries
of the row outside the column to zero imposes only two linear
constraints, leaving a nonzero matrix supported on a single column.
Such a matrix has rank one. Hence \(K=\Lambda\A_3\) cannot have
this form in~any~local~basis.

\paragraph{Entanglement-breaking subspaces.}
Neither example satisfies the entanglement-breaking subspace
criterion for additivity of the entanglement of
formation~\cite{VDC,ZC}. To see this, let \(V\colon A\to B\otimes E\)
map an orthonormal input basis to the displayed basis of \(K\)
in each example. Write \(\Phi(\tau)=\Tr_E(V\tau V^*)\) and
\(\Phi^c(\tau)=\Tr_B(V\tau V^*)\). We show that the Choi matrices
of both channels have a negative partial transpose.

In Example~1, the partial transpose on the input of the
unnormalized Choi matrix of \(\Phi\) is
\[
 \begin{pmatrix} I_3/3 & T/\sqrt{3}\\ T^*/\sqrt{3} & TT^*\end{pmatrix}.
\]
Its Schur complement \(TT^*-T^*T\) has last diagonal entry
\(-2/3\). For \(\Phi^c\), interchanging \(B\) and \(E\) replaces
\(T\) by \(T^{\trans}\) and gives a negative first diagonal entry.

In Example~2, let \(a,b\) be the input basis vectors mapped to
\(K_{12},K_{13}\). On \(\ket{a}\ket{3},\ket{b}\ket{2}\), the
partially transposed Choi matrices of \(\Phi\) and \(\Phi^c\)
have respective principal submatrices
\[
 \frac1{\sqrt{50}}\begin{pmatrix}0&6\\6&0\end{pmatrix}
 \quad\text{and}\quad
 \frac1{\sqrt{50}}\begin{pmatrix}0&1\\1&0\end{pmatrix}.
\]
The off-diagonal entries come from \(K_{13}K_{12}^*\) and
\(K_{13}^{\trans}\overline{K}_{12}\). Both submatrices have a
negative eigenvalue. Thus in each example neither \(\Phi\) nor
\(\Phi^c\) is entanglement breaking.

\paragraph{Entanglement in the antisymmetric subspace.}
The diagonal scaling in Example~2 preserves Schmidt rank but changes
the entanglement of the vectors. In the unscaled space \(\A_3\)
studied by Shimono~\cite{Shimono} and Matsumoto and Yura~\cite{MY},
every unit vector has two equal nonzero singular values and hence
entanglement \(\log 2\). Ximing Wang~\cite[Theorem~1]{Wang} gives a
maximum output purity formula for the corresponding channel with
any partner in this dimension. In \(\Lambda\A_3\), the squared
Schmidt coefficients of \(K_{12}\) and \(K_{13}\) are
\((1/5,4/5)\) and \((1/10,9/10)\), respectively. Thus \(K\) is not an
equal-entanglement subspace in the sense of
Liu et al.~\cite[Definition~6]{Liu}.

\paragraph{Holevo additivity.}
Corollary~\ref{cor:holevo} gives strong Holevo additivity in both
examples, even though neither channel satisfies the low-noise
condition of Zhang and Fang~\cite[Theorem~2.2]{ZF} on the full
input space. For an average input of rank \(r\ge2\) with support
\(X\), their sufficient condition requires, for a universal
constant \(a>0\),
\[
 \Delta(\Phi^c|_X)
 =\sup_{\rho,\sigma\ \mathrm{on}\ X}
   \trn{\Phi^c(\rho)-\Phi^c(\sigma)}
 \le e^{-ar}<1 .
\]
Here the norm is the full trace norm. In Example~1, the two basis
inputs give environment states \(I_3/3\) and \(T^*T\). The latter
has eigenvalues \((3\pm\sqrt5)/6,0\), so
\(\trn{T^*T-I_3/3}=(1+\sqrt5)/3>1\). In Example~2, the inputs
corresponding to \(K_{13},K_{23}\) give diagonal environment states
with entries \((9/10,0,1/10)\) and \((0,9/13,4/13)\). The trace
norm of their difference is \(9/5\).

\subsection{An open problem in dimension three}

When \(A\), \(B\), and \(E\) are qutrits, Corollary~\ref{cor:moe}
shows that a violation of additivity requires both a joint pure
input of Schmidt rank three and an invertible matrix in \(VA\).
In Example~2, every matrix in \(VA\) is singular, so strong
additivity holds. The following question allows arbitrary
environment dimensions.

\noindent\textbf{Open problem.}
Can two qutrit-to-qutrit channels \(\Phi\) and \(\Psi\) violate
additivity of the minimum output von Neumann entropy, i.e., satisfy
\[
 \Smin(\Phi\otimes\Psi)<\Smin(\Phi)+\Smin(\Psi)?
\]

\section*{Statements and Declarations}

\subsection*{AI Disclosure}

OpenAI's GPT-6.3 Astra generated all mathematical derivations in this paper.
The authors used GPT-6.3 Astra and Google's Neon to help organize and
write the manuscript. They take full responsibility for the content of this work.

\clearpage
\appendix
\setcounter{page}{1}
\renewcommand{\thepage}{S\arabic{page}}
\renewcommand{\thesection}{S\arabic{section}}
\renewcommand{\theHsection}{supp.\arabic{section}}
\setcounter{equation}{0}
\renewcommand{\theequation}{S\arabic{equation}}
\renewcommand{\theHequation}{supp.\arabic{equation}}
\setcounter{figure}{0}
\renewcommand{\thefigure}{S\arabic{figure}}
\renewcommand{\theHfigure}{supp.\arabic{figure}}
\renewcommand{\thelemma}{S\arabic{lemma}}
\newcommand{\contentslineS}[1]{%
 \noindent\hyperref[#1]{\textcolor{tocblue}{\makebox[2.8em][l]{\ref*{#1}}%
 \nameref*{#1}\nobreak\dotfill\pageref*{#1}}}\par}
\pdfbookmark[0]{Supplemental Material}{supplement}

\begin{center}
 {\Large\bfseries Supplemental Material: Strong additivity of minimum output\\[2pt]
 von Neumann entropy for all qubit-input channels\par}
\end{center}
\vspace{0.4em}

\noindent As Figure~\ref{fig:proof-structure} shows, both parts of
Theorem~\ref{thm:main} rely on the scalar reduction in
Lemma~\ref{lem:scalar}, proved in Sections~\ref{sup:setup}--\ref{sup:diag}.
Section~\ref{sup:reduction} uses Lemma~\ref{lem:scalar}(i) to prove
\textup{(1A)}. Section~\ref{sup:structure} uses Lemma~\ref{lem:scalar}(ii)
to derive the six-block entropy bound (Lemma~\ref{lem:six}), then
combines it with the classification of \(K\) in Lemma~\ref{lem:class}
to prove \textup{(1B)}.

% Keep the proof diagram above the contents, with links to the statements.
\par\medskip
\noindent\begin{minipage}{\linewidth}
\centering
\begin{tikzpicture}[
  x=1cm,y=1cm,
  box/.style={draw=tocblue!52,fill=tocblue!3,line width=.55pt,
    rounded corners=2.5pt,align=center,font=\small,
    inner xsep=4pt,inner ysep=3pt,minimum height=9mm},
  spine/.style={box,minimum width=8.4cm},
  branch/.style={box,minimum height=13mm,minimum width=3.62cm},
  part/.style={box,minimum width=7.5cm,fill=tocblue!7},
  flow/.style={->,>=stealth,line width=.7pt,draw=black!72},
  note/.style={font=\footnotesize,fill=white,inner sep=2pt,text=black!85}
]
 % The two parts of the scalar reduction have a common proof.
 \node[spine] (probe) at (0,0)
   {\hyperref[lem:probe]{\textcolor{tocblue}{\textbf{Lemma~\ref*{lem:probe}}}}
    \quad Probe estimate};
 \node[spine] (transport) at (0,-1.8)
   {\hyperref[lem:transport]{\textcolor{tocblue}{\textbf{Lemma~\ref*{lem:transport}}}}
    \quad Frequency transport};
 \node[spine,draw=tocblue,fill=tocblue!8] (scalar) at (0,-3.6)
   {\hyperref[lem:scalar]{\textcolor{tocblue}{\textbf{Lemma~\ref*{lem:scalar}}}}
    \quad\textbf{Scalar reduction}};
 \draw[flow] (probe) -- node[note,right=3pt] {Fourier analysis} (transport);
 \draw[flow] (transport) -- node[note,right=3pt]
   {Simultaneous diagonalization (Sec.~\ref{sup:diag})} (scalar);

 % Classification is independent of scalar reduction.
 \node[branch,minimum width=7.5cm] (two) at (-3.95,-6.15)
   {\hyperref[eq:retain]{\textcolor{tocblue}{\textbf{Two-term entropy bound}}}\\[1pt]
    Convex roof argument};
 \node[branch] (six) at (2,-6.15)
   {\hyperref[lem:six]{\textcolor{tocblue}{\textbf{Lemma~\ref*{lem:six}}}}\\[1pt]
    Six-block bound};
 \node[branch] (class) at (5.9,-6.15)
   {\hyperref[lem:class]{\textcolor{tocblue}{\textbf{Lemma~\ref*{lem:class}}}}\\[1pt]
    Classification of \(K\)};
 \coordinate (split) at (0,-4.45);
 \draw[flow] (scalar.south) -- (split) -| (two.north);
 \draw[flow] (split) -| (six.north);
 \node[note] at (-3.95,-4.92) {\textbf{(i)}\enspace Two tensor terms};
 \node[note] at (2,-4.92) {\textbf{(ii)}\enspace Phases and concavity};

 \node[part] (partA) at (-3.95,-7.98)
   {\hyperref[sup:reduction]{\textbf{Part (1A)}}\quad \(r(K)\le 2\)};
 \node[part] (partB) at (3.95,-7.98)
   {\hyperref[sup:structure]{\textbf{Part (1B)}}\quad \(u(K)\le 2\)};
 \draw[flow] (two.south) -- (partA.north);
 \draw[flow] (six.south) -- (six.south |- partB.north);
 \draw[flow] (class.south) -- (class.south |- partB.north);

 \node[box,draw=tocblue,minimum width=11.8cm,minimum height=14mm] (main) at (0,-10)
   {\hyperref[thm:main]{\textcolor{tocblue}{\textbf{Theorem~\ref*{thm:main}}}}
    \quad\textbf{Strong superadditivity}\\[2pt]
    \(\EF(BD:EF)_\omega\ge\EF(B:E)_\omega+\EF(D:F)_\omega\)};
 \draw[flow] (partA.south) -- (partA.south |- main.north);
 \draw[flow] (partB.south) -- (partB.south |- main.north);
\end{tikzpicture}
% Give the nonfloating diagram a standard figure caption within this minipage.
\makeatletter
\def\@captype{figure}
\makeatother
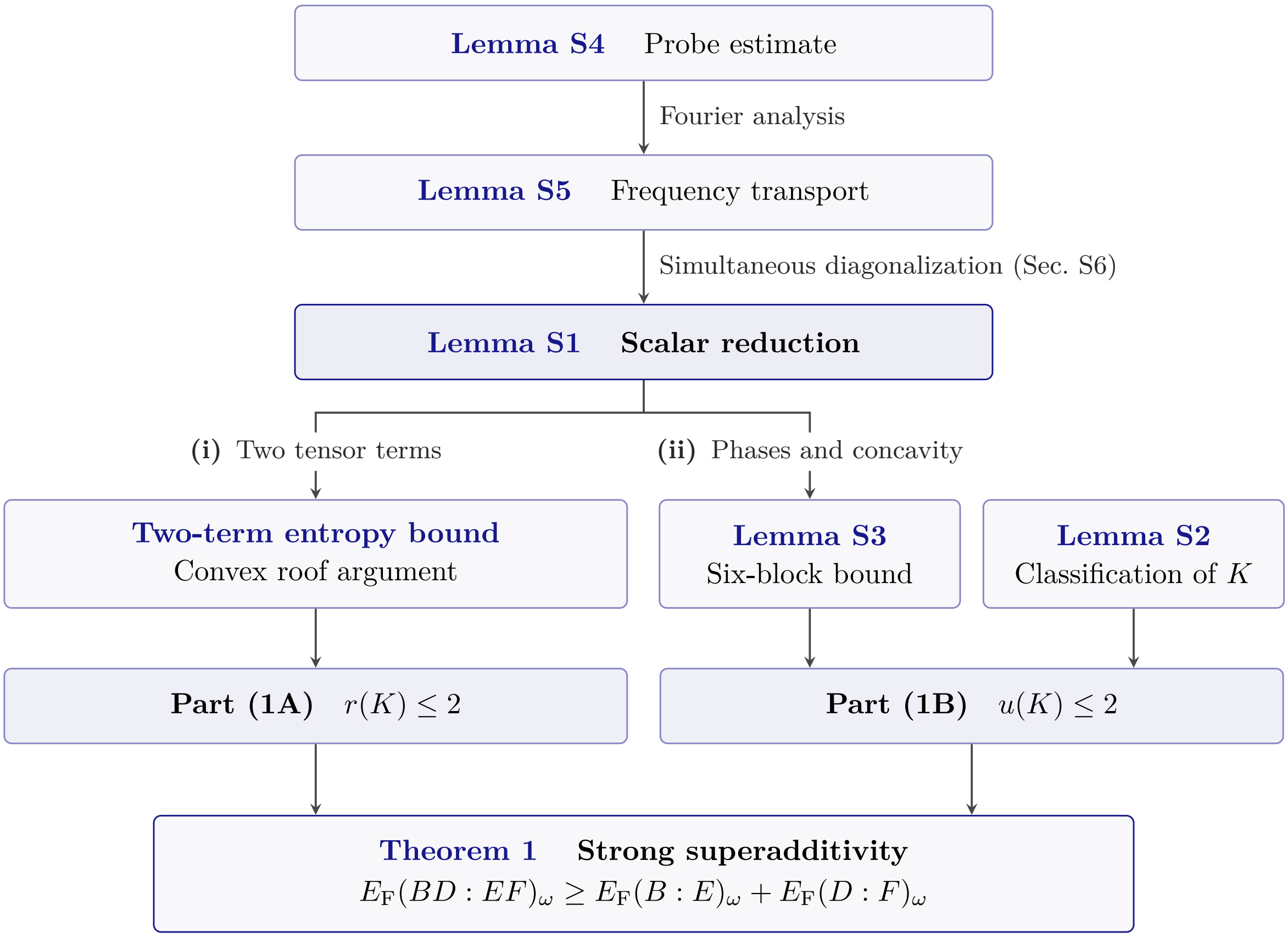
\caption{Structure of the proof of Theorem~\ref{thm:main}.
Arrows indicate logical dependencies.}
\label{fig:proof-structure}
\end{minipage}\par

\vspace{0.8em}
\noindent\textbf{Contents}\par\smallskip
\begingroup
\setlength{\parskip}{2pt}
\contentslineS{sup:reduction}
\contentslineS{sup:structure}
\contentslineS{sup:setup}
\contentslineS{sup:var}
\contentslineS{sup:freq}
\contentslineS{sup:diag}
\endgroup
\clearpage

\section{Reduction to pure states and proof of \texorpdfstring{\textup{(1A)}}{(1A)}}\label{sup:reduction}

We first reduce both parts of Theorem~\ref{thm:main} to pure states.
Let \(\omega=\sum_j t_j\proj{\zeta_j}\) attain \(\EF(BD:EF)_\omega\),
and omit all zero weights. Put \(K=\supp\omega_{BE}\) and let \(P\)
project onto \(K^\perp\). Then
\[
 0=\Tr(P\omega_{BE})=\sum_j t_j\Tr\bigl(P(\zeta_j)_{BE}\bigr).
\]
Each term is nonnegative, so \(\supp(\zeta_j)_{BE}\subseteq K\)
for every \(j\). Both \(r\) and \(u\) can only decrease or stay the
same on passing to a subspace. We can therefore apply the pure-state
case of~\eqref{eq:ssa} to each \(\zeta_j\). Convexity of \(\EF\) on the
two marginals then gives
\begin{align*}
 \EF(BD:EF)_\omega
 &=\sum_j t_j S\bigl((\zeta_j)_{BD}\bigr)\\
 &\ge\sum_j t_j\bigl(\EF(B:E)_{\zeta_j}+\EF(D:F)_{\zeta_j}\bigr)
  \ge\EF(B:E)_\omega+\EF(D:F)_\omega.
\end{align*}

In the rest of the proof \(\zeta\) is a unit vector,
\(K=\supp\zeta_{BE}\), and \(Z\) is its coefficient matrix across
\(BD:EF\). The left side of~\eqref{eq:ssa} is \(\ent{Z}=S(ZZ^*)\).
For \(P\ge0\) and any matrix \(X\), set
\[
 \phi(t)=t\log t,\qquad g(P)=\Tr\phi(P),\qquad G(X)=g(XX^*).
\]
If \(p=\hs{X}^2>0\), then \(G(X)=\phi(p)-p\ent{X}\).
We take \(p\ent{X}=0\) at \(X=0\). This convention lets us sum the
contributions of the blocks of \(Z\), even when some vanish.

\subsection{Scalar-reduction lemma}

For a tuple \(Y=(Y_e)\) of matrices of the same size and a Hermitian
matrix \(\cost\) indexed by the blocks, write
\[
 |Y|^2=\sum_e\hs{Y_e}^2,\qquad
 \ip{Y}{\cost Y}=\sum_{e,f}\cost_{ef}\Tr(Y_e^*Y_f),
\]
taking inner products to be linear in the second argument.

\begin{samepage}
\begin{lemma}[Scalar reduction]\label{lem:scalar}
Consider either of the following choices of \(\K\) and \(\cost\).
\begin{itemize}
 \item[\textup{(i)}] \(\K Y=K_0\otimes Y_0+K_1\otimes Y_1\), where
 \(\Tr(K_i^*K_j)=\delta_{ij}\). Here \(\cost\) is any Hermitian
 \(2\times2\) matrix.
 \item[\textup{(ii)}] \(\K Y=\sum_{i\ne j}E_{ij}\otimes Y_{ij}\),
 where \(1\le i,j\le3\). Here \(\cost\) is real diagonal on the six
 off-diagonal positions.
\end{itemize}
In either case, define
\begin{equation}\label{eq:objective}
 J_0(Y)=G(\K Y)-\sum_e G(Y_e)-\ip{Y}{\cost Y},
\end{equation}
and put \(m=2\) in~\textup{(i)} and \(m=6\) in~\textup{(ii)}.
For rectangular blocks of any common size,
\begin{equation}\label{eq:scalar}
 |Y|=1\quad\Longrightarrow\quad
 J_0(Y)\le\max_{z\in\C^m,\,|z|=1} J_0(z),
\end{equation}
where each block on the right-hand side is a scalar.
\end{lemma}
\end{samepage}

A diagonal \(\cost\) lets us weight the squared block norms separately.
In part~\textup{(i)} the off-diagonal entries also let us specify a
linear functional of the complex overlap \(\Tr(Y_1^*Y_0)\). We will
use this freedom to control the whole state on \(BE\).
Sections~\ref{sup:setup}--\ref{sup:diag} prove the lemma.

\subsection{Proof of condition \texorpdfstring{\textup{(1A)}}{(1A)}}

Assume Lemma~\ref{lem:scalar}(i). For \(\dim K=1\), the vector
\(\zeta\) factors across \(BE:DF\) and~\eqref{eq:ssa} holds with
equality. For \(\dim K=2\), choose any orthonormal basis
\(K_0,K_1\) of \(K\) and expand \(Z\) as in~\eqref{eq:two}.
In this basis \(\zeta_{BE}\) has matrix
\[
 \rho=\begin{pmatrix}
  p_0 & \Tr(Y_1^*Y_0)\\
  \Tr(Y_0^*Y_1) & p_1
 \end{pmatrix},
\]
so \(\ip{Y}{\cost Y}=\Tr(\cost\rho)\). Both \(p_i\) are positive
because \(\rho\) has full rank. Set \(p=(p_0,p_1)\). For a unit
vector \(z\in\C^2\) write
\[
 q(z)=(|z_0|^2,|z_1|^2),\qquad
 D(q\Vert p)=\sum_{i:\,q_i>0}q_i\log(q_i/p_i),
\]
where \(D\) is the classical relative entropy. Replacing \(Y_i\)
by the scalar \(z_i\) changes the distribution of squared norms from
\(p\) to \(q(z)\).

Keep \(p\) fixed. For a qubit state \(\tau\), take the minimum over
pure-state ensembles with \(t_j\ge0\), \(\sum_j t_j=1\), and
\(\|z_j\|=1\), and define
\begin{equation}\label{eq:affine}
 f_p(\tau)=\min_{\tau=\sum_j t_j z_jz_j^*}
 \sum_j t_j\bigl(\ent{\K z_j}+D(q(z_j)\Vert p)\bigr).
\end{equation}
The function on pure states is continuous, so the convex hull of its
graph is compact and the minimum is attained. Mixing ensembles shows
that \(f_p\) is convex. The full-rank state \(\rho\) lies in the
relative interior of the set of qubit states. Hence \(f_p\) has a
supporting affine functional at \(\rho\). Absorbing the constant into
a multiple of the identity gives a Hermitian matrix \(H\) with
\[
 \Tr(H\rho)=f_p(\rho),\qquad
 \Tr(H\tau)\le f_p(\tau)\quad\text{for every qubit state }\tau.
\]
All unit vectors of positive weight in an ensemble of \(zz^*\)
agree with \(z\) up to a phase. Thus
\(z^*Hz\le\ent{\K z}+D(q(z)\Vert p)\).

Choose \(\cost=-H-\diag(\log p_0,\log p_1)\). At \(Y\) this cancels
the terms \(p_i\log p_i\), and at a scalar tuple \(z\) it gives
the relative entropy in~\eqref{eq:affine}. Indeed,
\begin{align*}
 J_0(z)&=z^*Hz-\ent{\K z}-D(q(z)\Vert p)\le 0,\\
 J_0(Y)&=\Tr(H\rho)-\ent{Z}+\sum_{i=0}^1 p_i\ent{Y_i}.
\end{align*}
Since \(|Y|=1\), Lemma~\ref{lem:scalar}(i) gives \(J_0(Y)\le0\), or
\begin{equation}\label{eq:kl}
 \ent{Z}\ge f_p(\rho)+\sum_{i=0}^1 p_i\ent{Y_i}.
\end{equation}
If we remove the nonnegative \(D\) term from~\eqref{eq:affine},
the minimum at \(\rho\) is precisely \(\EF(B:E)_\zeta\). Indeed, the
map \(z\mapsto z_0K_0+z_1K_1\) takes ensembles of \(\rho\) onto those
of \(\zeta_{BE}\). This proves~\eqref{eq:retain}. The last sum
in~\eqref{eq:kl} is the mean entanglement of the ensemble
\(\{p_i,Y_i/\sqrt{p_i}\}\) of \(\zeta_{DF}\). It is at least
\(\EF(D:F)_\zeta\), proving~\textup{(1A)}.

The relative entropy can account for the entire lower bound.
Take \(K_i=E_{ii}\) and \(Y_i=E_{ii}/\sqrt{2}\), with the matrix
units indexed by \(i=0,1\). Both marginals are separable and
\(p_0=p_1=1/2\). For every unit \(z\),
\[
 \ent{\K z}=-\sum_i q_i\log q_i,\qquad
 D(q\Vert p)=\log 2+\sum_i q_i\log q_i .
\]
Thus \(f_p(\rho)=\log 2=\ent{Z}\), while the right side
of~\eqref{eq:retain} is zero.

\subsection{Failure of the strengthened bound for rank three}\label{sup:three}

Kumar~\cite[Condition~2 and note~23]{Kumar} observed that one
cannot in general keep both ensemble averages from a Schmidt
decomposition. In~\eqref{eq:retain} we keep only the average on
\(DF\). With three terms, even this can fail. The following example
still violates the proposed extension if we replace \(\EF(B:E)_\zeta\)
by the least entropy on \(\supp\zeta_{BE}\).

Let \(B,D,F\) be qubits and \(\dim E=4\). Denote the normalized
symmetric \(m\)-qubit vector of Hamming weight \(j\) by \(s_j^{(m)}\)
and the projection onto the symmetric subspace by \(\Pi_{\rm sym}^{(m)}\).
Take
\[
 \ket{\zeta}=\frac{1}{2}\sum_{j=0}^3\ket{s_j^{(3)}}_{BDF}\ket{j}_E.
\]
The state on \(BDF\) is \(\Pi_{\rm sym}^{(3)}/4\). Tracing out \(B\)
gives \(s_i^{(2)}\) weight \((3-i)/12\) from \(s_i^{(3)}\) and
\((i+1)/12\) from \(s_{i+1}^{(3)}\). Thus
\(\zeta_{DF}=\Pi_{\rm sym}^{(2)}/3\). By symmetry the same holds on
\(BD\), so \(S(\zeta_{BD})=\log 3\).

The three nonzero Schmidt coefficients across \(BE:DF\) are equal.
Hence \(v\mapsto x(v)=\sqrt{3}\,{}_{DF}\langle v|\zeta\rangle\)
is antiunitary from the symmetric subspace of \(DF\) onto
\(\supp\zeta_{BE}\). Take the orthonormal Bell basis
\((\ket{00}\pm\ket{11})/\sqrt{2}\), \((\ket{01}+\ket{10})/\sqrt{2}\)
of that symmetric subspace. Measuring \(BE\) in the corresponding
basis \(x(v)\) gives each Bell vector on \(DF\) with probability
\(1/3\), for a mean entropy of \(\log 2\).

For \(x=x(v)\) with \(v\) unit and any unit qubit vector \(b\in B\),
\[
 \bigl\|{}_B\langle b|x\rangle\bigr\|^2
 =\frac{3}{4}\bigl\|\Pi_{\rm sym}^{(3)}(b\otimes v)\bigr\|^2
 \le\frac{3}{4},
\]
with equality at \(b=\ket{0}\) and \(v=\ket{00}\). The largest
squared Schmidt coefficient of \(x\) is therefore at most \(3/4\),
and the bound is attained. As \(B\) is a qubit, the least entropy
on this support is \(h(1/4)\), where
\(h(t)=-t\log t-(1-t)\log(1-t)\). Adding the Bell average gives
an excess over \(S(\zeta_{BD})\) of
\[
 h(1/4)+\log 2-\log 3=\frac{1}{4}\log\frac{4096}{2187}>0.
\]
The failure concerns the specified ensemble. The same state on
\(DF\) also has a product ensemble. Summing over the six unit
eigenvectors \(v\) of the three Pauli matrices gives
\[
 \frac{1}{6}\sum_v\proj{v}^{\otimes 2}
 =\frac{1}{4}I\otimes I+\frac{1}{12}\sum_{\alpha=x,y,z}\sigma_\alpha\otimes\sigma_\alpha
 =\frac{1}{3}\Pi_{\rm sym}^{(2)},
\]
so \(\EF(D:F)_\zeta=0\). In fact this example satisfies
\textup{(1B)} because \(B\) is a qubit. It violates neither
\eqref{eq:ssa} nor the minimum output entropy bound.

\section{Proof of \texorpdfstring{\textup{(1B)}}{(1B)}: classification and the six-block entropy bound}\label{sup:structure}

First restrict \(B\) and \(E\) to the supports of \(\zeta_B\) and
\(\zeta_E\), of dimensions \(b\) and \(e\). The inclusions of the local
supports are isometries and preserve all quantities in~\eqref{eq:ssa}. If \(b\le2\) or
\(e\le2\), the result follows from Goel~\cite[Theorem~1.1]{Goel}
and Adesso and Fang~\cite[Theorem~1]{AF}, embedding a line into
a qubit if needed. We may thus assume \(b,e\ge3\).

\subsection{Classification of reduced matrix spaces}

The classification of matrix spaces allows arbitrary invertible
changes of basis. These may change entropy. We record the forms
that can be reached using only local unitaries.

\begin{lemma}\label{lem:class}
Suppose \(b,e\ge3\), both local supports are full and \(u(K)\le2\).
After local unitary changes of basis, either
\begin{equation}\label{eq:star}
 K\subseteq\left\{\begin{pmatrix}a & x\\ y & 0\end{pmatrix}
 : a\in\C,\quad x\in\C^{1\times(e-1)},\quad y\in\C^{(b-1)\times 1}\right\},
\end{equation}
or \(b=e=3\) and \(K=\Lambda\A_3\) for a positive diagonal matrix
\(\Lambda\), where \(\A_3\) is the space of skew-symmetric
\(3\times3\) matrices.
\end{lemma}

\begin{proof}
The ranges of the matrices in \(K\) span \(\C^b\), and the common
kernel is zero, since both local supports are full. Thus \(K\)
is \emph{reduced}. Its maximum rank must be two. In a space of
maximum rank one, all ranges lie in one line or all kernels contain
a common hyperplane~\cite[Sec.~1]{Pazzis}.

By Proposition~1.1 of~\cite{Pazzis}, a reduced space of maximum rank
two with \(b,e\ge3\) is either equivalent to a subspace of
\(\mathcal R(1,1)\) or primitive. The first alternative means that
there are a hyperplane \(H\subset\C^e\) and a line \(L\subset\C^b\)
such that \(XH\subseteq L\) for every \(X\in K\). Choose the first
domain vector normal to \(H\) and the first range vector along \(L\).
Completing these to orthonormal bases gives~\eqref{eq:star}.

Over \(\C\), Atkinson's classification of primitive
spaces~\cite{Atkinson} gives \(b=e=3\) and \(K=P\A_3 Q\) for
invertible \(P,Q\) in the second case
(see also~\cite[Sec.~1]{Pazzis}). For any invertible \(R\),
\(R\A_3R^{\trans}=\A_3\). Taking \(R=Q^{-\trans}\) gives
\(K=(PQ^{-\trans})\A_3\). Write a singular value decomposition
\(PQ^{-\trans}=U\Lambda V^*\). Applying the same identity with
\(R=V^*\) gives
\[
 K=U\Lambda V^*\A_3=U\Lambda\A_3 V^{\trans}.
\]
We can remove \(U\) and \(V^{\trans}\) by local unitaries, leaving
the positive diagonal factor \(\Lambda\).
\end{proof}

\paragraph{One-row-and-one-column supports.}
Let \(b_0,e_0\) be the first basis vectors in~\eqref{eq:star}.
The inclusion there means exactly that
\[
 K\subseteq (\C b_0\otimes E)+(B\otimes\C e_0),
\]
which is the hypothesis of Tang et al.~\cite[Eq.~(4.1) and Theorem~4.1]{Tang}. Their theorem gives
\eqref{eq:ssa} even for correlated mixed extensions.

For channels this support condition has a simple interpretation.
If \(VA\) lies in the displayed subspace, put
\(L=(I_B\otimes\langle e_0|)V\). The component of \(V\) orthogonal
to \(B\otimes\C e_0\) has range in \(\C b_0\otimes e_0^\perp\).
The partial trace removes the cross terms, so \(V^*V=I_A\) gives
\[
 \Phi(\tau)=L\tau L^*+\Tr\bigl((I_A-L^*L)\tau\bigr)\proj{b_0}.
\]
Conversely, for any contraction \(L\colon A\to B\) this channel
has an isometry \(Vx=Lx\otimes e_0+b_0\otimes\sqrt{I_A-L^*L}\,x\)
with \(E=\C e_0\oplus A\). For these rank-one-reset channels
with \(\dim A,\dim B\ge2\),
Pullagurla~\cite[Theorem~2(a)]{Pullagurla} proves additivity of
the minimum output R\'enyi entropy with every partner for
\(1\le p\le\infty\), including~\eqref{eq:moe} at \(p=1\).

\subsection{The scaled skew-symmetric case \texorpdfstring{\(K=\Lambda\A_3\)}{K = Lambda A3}}

Every matrix in \(K=\Lambda\A_3\) has zero diagonal. Its six
remaining positions give six blocks of \(Z\). We use the following
bound, proved in Section~\ref{sup:curvature}.

\begin{lemma}[Six blocks]\label{lem:six}
Let \(Z=[Z_{ij}]_{i,j=1}^3\) have zero diagonal blocks and \(\hs{Z}=1\).
Let \(L\) be a real \(3\times3\) matrix with \(|L_{ij}|=\hs{Z_{ij}}\)
for all \(i,j\) and \(L_{ij}L_{kj}\le0\) in each column \(j\), where
\(\{i,k,j\}=\{1,2,3\}\). Then
\begin{equation}\label{eq:six}
 \ent{Z}\ge\ent{L}+\sum_{i\ne j}\hs{Z_{ij}}^2\ent{Z_{ij}}.
\end{equation}
\end{lemma}

Taking all six norms with positive signs can give a false lower
bound. Up to row and column permutations and sign changes, the
example of Pullagurla~\cite[Theorem~4 and p.~17]{Pullagurla} is
\[
 M=\begin{pmatrix}0 & 1 & -1\\ -1 & 0 & 1\\ 1 & -1 & 0\end{pmatrix},\qquad
 M_+=\begin{pmatrix}0 & 1 & 1\\ 1 & 0 & 1\\ 1 & 1 & 0\end{pmatrix}.
\]
The eigenvalues of \(MM^*\) are \(3,3,0\), while those of
\(M_+M_+^*\) are \(4,1,1\). Thus
\(\ent{M}-\ent{M_+}=\tfrac13\log(16/27)<0\).
For \(Z=M/\sqrt6\) the signed choice \(L=Z\) gives equality
in~\eqref{eq:six}. Opposite signs in each column are one sufficient
choice. Changing the sign of a whole row preserves all moduli and
singular values, so other choices work as well.

\paragraph{Proof of~\textup{(1B)} for \(K=\Lambda\A_3\).}
Write \(\Lambda=\diag(d_1,d_2,d_3)\) with \(d_i>0\). Take the cyclic
order \(\mathcal I=\{(1,2),(2,3),(3,1)\}\) and the orthonormal basis
\[
 K_{ij}=\frac{d_i E_{ij}-d_j E_{ji}}{\sqrt{d_i^2+d_j^2}}\qquad ((i,j)\in\mathcal I).
\]
Expand \(Z=\sum_{(i,j)\in\mathcal I}K_{ij}\otimes Y_{ij}\) and set
\(p_{ij}=\hs{Y_{ij}}^2\). The two blocks at \(ij\) and \(ji\) are
scalar multiples of \(Y_{ij}\). Their squared norms are
\(d_i^2p_{ij}/(d_i^2+d_j^2)\) and \(d_j^2p_{ij}/(d_i^2+d_j^2)\),
which sum to \(p_{ij}\). Choose
\(L=\sum_{(i,j)\in\mathcal I}\sqrt{p_{ij}}\,K_{ij}\).
Then \(L\) belongs to \(K\), and the cyclic order gives opposite
signs in each column whenever both entries are nonzero.
Lemma~\ref{lem:six} now gives
\begin{equation}\label{eq:filtered}
 \ent{Z}\ge\ent{L}+\sum_{(i,j)\in\mathcal I}p_{ij}\ent{Y_{ij}}.
\end{equation}
Measuring \(BE\) in the basis \(K_{ij}\) gives the ensemble
\(\{p_{ij},Y_{ij}/\sqrt{p_{ij}}\}\) on \(DF\), omitting zero weights.
The sum in~\eqref{eq:filtered} is therefore at least
\(\EF(D:F)_\zeta\).

To estimate the first term, we seek an ensemble of \(\zeta_{BE}\)
in which every vector has the same three probabilities \(p_{ij}\)
in this basis. Only two probabilities are independent. Apply
Tang et al.~\cite[Lemma~4.3]{Tang} to \(\zeta_{BE}\) with observables
\(\proj{K_{12}}\) and \(\proj{K_{23}}\). The resulting ensemble satisfies
\[
 \zeta_{BE}=\sum_s t_s\proj{x_s},\qquad x_s\in K,\qquad
 |\langle K_{ij},x_s\rangle|^2=p_{ij}\quad ((i,j)\in\mathcal I),
\]
since \(p_{31}=1-p_{12}-p_{23}\). For each \(x_s\), write its
coefficients as \(\sqrt{p_{ij}}e^{\ii\varphi_{ij}}\), assigning
arbitrary phases to zero entries. Solve
\(\theta_i+\theta_j=\varphi_{ij}\) on the three edges by taking
\(2\theta_1=\varphi_{12}+\varphi_{31}-\varphi_{23}\) and cyclic
permutations. For \(U=\diag(e^{\ii\theta_1},e^{\ii\theta_2},e^{\ii\theta_3})\)
the coefficient matrix of \(x_s\) is \(ULU^{\trans}\).
Every ensemble member thus has entropy \(\ent{L}\), which proves
\(\ent{L}\ge\EF(B:E)_\zeta\). Together with~\eqref{eq:filtered} this
establishes \textup{(1B)} subject to Lemma~\ref{lem:six}.

\subsection{Proof of the six-block entropy bound}\label{sup:curvature}

Pad the block rows and columns of \(Z\) with zeros to make all
blocks square of the same order. This preserves all nonzero singular
values, both of \(Z\) and of the individual blocks.
Lemma~\ref{lem:scalar}(ii) allows the six scalars to vary freely.
To obtain~\eqref{eq:six} we must fix their moduli at the six block norms.

Let \(p=(p_{ij})_{i\ne j}\) be six nonnegative numbers. Their sum
need not be one. Choose a real \(3\times3\) matrix \(L\) with
\(L_{jj}=0\) and \(|L_{ij}|^2=p_{ij}\) for \(i\ne j\).
In each column \(j\), choose the signs so that \(L_{ij}L_{kj}\le0\)
for the two rows \(i,k\) distinct from \(j\). Define
\begin{equation}\label{eq:curvfun}
 R=LL^{\trans},\qquad \mathcal F(p)=g(R)-\sum_{i\ne j}\phi(p_{ij}).
\end{equation}
The products in each column are fixed by the moduli, so \(R\)
does not depend on which of the two entries receives a minus sign.
We will use two properties.
\begin{enumerate}
 \item For every complex \(3\times3\) matrix \(Z\) with the same
 entry moduli as \(L\), we have \(G(Z)\le G(L)\).
 \item The function \(\mathcal F(p)\) is concave on \(\R_{\ge 0}^6\).
\end{enumerate}

First suppose both properties hold. Take \(p_{ij}=\hs{Z_{ij}}^2\)
for the blocks in Lemma~\ref{lem:six}, initially with all \(p_{ij}>0\).
Since \(\Tr R=\sum_{i\ne j}p_{ij}\), the terms in \(t\log t\)
cancel when we scale \(p\) by \(t>0\), giving
\(\mathcal F(tp)=t\mathcal F(p)\). A supporting affine functional
from above at \(p\) therefore agrees with \(\mathcal F\) along the
ray through \(p\), so its constant term vanishes. For some
\(\gamma\in\R^6\) we have
\[
 \mathcal F(q)\le\gamma\cdot q\quad (q\ge 0),\qquad \mathcal F(p)=\gamma\cdot p.
\]
For a scalar tuple \(z\) with squared moduli \(q\), property~(1)
gives \(J_0(z)\le\mathcal F(q)-\gamma\cdot q\le0\) for
\(\cost=\diag(\gamma)\). Equality holds for the six entries of \(L\),
which form a unit tuple. Lemma~\ref{lem:scalar}(ii) now yields
\[
 G(Z)-\sum_{i\ne j}G(Z_{ij})\le\gamma\cdot p=G(L)-\sum_{i\ne j}\phi(p_{ij}),
\]
which gives~\eqref{eq:six} by the identity for \(G\) in
Section~\ref{sup:reduction}. Normalized tuples with all blocks nonzero
are dense. Continuity, with the convention for zero blocks in that
section, proves the general case.

\paragraph{Optimal phase assignment.}

Each pair of rows has only one common allowed column. Thus for a
scalar matrix \(Z\) as in property~(1), \(ZZ^*\) has the same
diagonal entries and off-diagonal moduli as \(R\). All off-diagonal
entries of \(R\) are nonpositive.

Fix \(\varepsilon>0\) and set \(A=R+\varepsilon I\).
We compare \(A\) with \emph{any} Hermitian matrix \(B\) obtained by
changing the off-diagonal phases of \(A\). For every \(v\in\C^3\),
\(v^*Bv\ge |v|^{\trans}A|v|\), with entrywise moduli, so \(B>0\).
For \(t\ge0\) the two determinant expansions agree except for the
two cyclic products. Hence
\[
 \det(B+tI)-\det(A+tI)
 =2\Re(B_{12}B_{23}B_{31})+2|A_{12}A_{23}A_{31}|\ge 0.
\]
For \(x\ge0\), integrating up to a finite endpoint and taking the
limit gives
\begin{equation}\label{eq:xlogx}
 x\log x=x+\int_0^\infty\left(\frac{x}{1+t}-\log(1+x/t)\right)\dd t
\end{equation}
Since \(\Tr A=\Tr B\), subtracting the two trace formulas gives
\[
 g(A)-g(B)=\int_0^\infty\log\frac{\det(B+tI)}{\det(A+tI)}\dd t\ge 0.
\]
Taking \(B=ZZ^*+\varepsilon I\) and letting \(\varepsilon\downarrow0\)
proves property~(1). We will also use the comparison at positive
\(\varepsilon\) to bound a second derivative.

\paragraph{Second variation along a line.}

For property~(2) we follow the decomposition into column weights
and directions and the weighted Cauchy--Schwarz argument of
Adesso and Fang~\cite[App.~C, Lemma~9, Eq.~(C1) in the PDF]{AF}.
Here the three columns lie in different coordinate planes.
To prove the resulting column estimate we vary the phases of \(A\)
and compare two operators on real skew-symmetric matrices.

Keep \(\varepsilon>0\) fixed and suppose all six \(p_{ij}>0\).
Let \(\Ls=D\log_A\) be the Fr\'echet derivative of the logarithm
at \(A\), extended by complex linearity from Hermitian matrices to
all \(3\times3\) matrices. For \(\Ls\) and its inverse
\(\Omega=\Ls^{-1}\) we have
\begin{equation}\label{eq:diffLog}
 \Ls(H)=\int_0^\infty(A+tI)^{-1}H(A+tI)^{-1}\dd t,\qquad
 \Omega(H)=\int_0^1 A^s H A^{1-s}\dd s.
\end{equation}
In an eigenbasis of \(A\), the two integrals act on entry \(ik\)
by multiplication by \(1/m(a_i,a_k)\) and \(m(a_i,a_k)\), respectively.
Here the \(a_i\) are the eigenvalues of \(A\) and
\(m(a,b)=(a-b)/(\log a-\log b)\) is the logarithmic mean, with
\(m(a,a)=a\).

For \(i<k\), put \(\kappa_{ik}=-(\log A)_{ik}\).
All off-diagonal entries of \(A\) are strictly negative. The cofactor
formula then gives \((A+tI)^{-1}_{ik}>0\) for every \(t\ge0\).
Integrating this entry in \(t\) gives \(\kappa_{ik}>0\).

Vary \(p\) along a line, keeping the signs in \(L\) fixed.
Write column \(j\) of \(L\) as \(\sqrt{w_j}\,v_j\), where
\(w_j=p_{ij}+p_{kj}\) and \(v_j\) is a real unit vector in the plane
of the allowed coordinates \(i<k\) distinct from \(j\).
Choose a unit vector \(v_j^\perp\) in this plane orthogonal to \(v_j\).
At the point of differentiation write
\[
 \dot w_j=w_j t_j,\qquad
 \dot v_j=\tfrac{1}{2}\eta_j v_j^\perp,\qquad
 u_j=2|(v_j)_i(v_j)_k|,\qquad
 \kappa_j=\kappa_{ik}.
\]
Differentiating \(p_{lj}=w_j(v_j)_l^2\) yields
\begin{align*}
 \sum_{l=i,k}\frac{\dot p_{lj}^2}{p_{lj}}&=w_j(t_j^2+\eta_j^2),\\
 \frac{\dd^2}{\dd t^2}\sqrt{p_{ij}p_{kj}}
 &=-\frac{\sqrt{p_{ij}p_{kj}}}{4}
   \left(\frac{\dot p_{ij}}{p_{ij}}-\frac{\dot p_{kj}}{p_{kj}}\right)^2
  =-\frac{w_j\eta_j^2}{2u_j}.
\end{align*}
The diagonal of \(A\) is affine, and \(A_{ik}=-\sqrt{p_{ij}p_{kj}}\).
Hence \(\Tr\ddot A=0\), and the entries \(ik,ki\) together contribute
\(-w_j\kappa_j\eta_j^2/u_j\) to \(\Tr((\log A)\ddot A)\).
Differentiating \(g(A)\) twice therefore gives
\begin{equation}\label{eq:curv}
 \left(g(A)-\sum_{i\ne j}\phi(p_{ij})\right)''
 =\Tr\bigl(\dot A\Ls(\dot A)\bigr)
  -\sum_{j=1}^3 w_j\bigl(t_j^2+(1+\kappa_j/u_j)\eta_j^2\bigr).
\end{equation}

For any real symmetric matrix \(H\),
\begin{equation}\label{eq:dot}
 \Tr(\dot A H)=\sum_{j=1}^3 w_j
  \bigl(t_j\,v_j^{\trans}Hv_j+\eta_j\,(v_j^\perp)^{\trans}Hv_j\bigr).
\end{equation}
We will prove the column estimate
\begin{equation}\label{eq:column}
 \sum_{j=1}^3 w_j\left((v_j^{\trans}Hv_j)^2
  +\frac{u_j}{u_j+\kappa_j}\bigl((v_j^\perp)^{\trans}Hv_j\bigr)^2\right)
 \le\Tr\bigl(H\Omega(H)\bigr).
\end{equation}
To see why this suffices, take \(H=\Ls(\dot A)\), so
\(\Omega(H)=\dot A\). Weighted Cauchy--Schwarz in~\eqref{eq:dot},
followed by~\eqref{eq:column}, gives
\[
 |\Tr(\dot A H)|^2
 \le\left(\sum_{j=1}^3 w_j\bigl(t_j^2+(1+\kappa_j/u_j)\eta_j^2\bigr)\right)
    \Tr(\dot A H).
\]
The quantity \(\Tr(\dot A H)\) is nonnegative because \(\Ls\) is
positive as an operator for the trace inner product. If it is positive,
divide by it. If it vanishes, the desired sign in~\eqref{eq:curv} is
immediate. In both cases the second derivative is nonpositive.

\paragraph{Operator lower bound from phase variations.}

On the real skew-symmetric \(3\times3\) matrices use the inner product
\(\ip{Z}{W}_{\rm a}=\sum_{i<k}Z_{ik}W_{ik}
=\tfrac12\Tr(Z^{\trans}W)\). Since \(A\) is real symmetric,
\eqref{eq:diffLog} shows that \(\Ls\) and \(\Omega\) preserve real
matrices and commute with transposition (use \(s\mapsto1-s\) for
\(\Omega\)). Thus they are inverses on the real skew-symmetric
matrices as well. For each such \(Z\), let \(B(t)\) be Hermitian with
the same diagonal as \(A\) and upper entries
\[
 B_{ik}(t)=A_{ik}\exp(\ii t Z_{ik}/A_{ik})\qquad (i<k).
\]
Then \(B(0)=A\), \(B'(0)=\ii Z\), and
\(B''_{ik}(0)=-Z_{ik}^2/A_{ik}\) for \(i<k\).
The determinant comparison above applies to \(B(t)\) at this same
\(\varepsilon>0\), so \(g(B(t))\le g(A)\). Its second derivative
at zero is
\[
 \Tr\bigl((\ii Z)\Ls(\ii Z)\bigr)+\Tr\bigl((\log A)B''(0)\bigr).
\]
The first term is \(2\ip{Z}{\Ls Z}_{\rm a}\).
Using \(A_{ik}=R_{ik}<0\) in the second term and dividing by two yields
\[
 0\ge\ip{Z}{\Ls Z}_{\rm a}-\sum_{i<k}\frac{\kappa_{ik}}{|R_{ik}|}Z_{ik}^2.
\]
Both operators in this quadratic form comparison are positive
definite. Inversion reverses their order on the skew-symmetric space,
giving
\begin{equation}\label{eq:skew}
 \diag_{i<k}\bigl(|R_{ik}|/\kappa_{ik}\bigr)\le\Omega.
\end{equation}

\paragraph{Proof of the column estimate.}

Let \(H\) be real symmetric, set \(Z=AH-HA\), and define
\(\T(Y)=AY+YA\). The matrix \(Z\) is skew-symmetric.
For \(a,b>0\), the arithmetic--geometric mean inequality applied to
\(a^s b^{1-s}\) and \(a^{1-s}b^s\), followed by integration, gives
\(m(a,b)\ge\sqrt{ab}\). Equivalently,
\[
 a+b-2m(a,b)\le\frac{(a-b)^2}{a+b+2m(a,b)}.
\]
In a real orthonormal eigenbasis of \(A\), multiply this inequality for
\(a=a_i,b=a_k\) by \(H_{ik}^2\) and sum over \(i<k\). Since the
diagonal terms on the left cancel and \(Z_{ik}=(a_i-a_k)H_{ik}\),
we obtain
\begin{equation}\label{eq:logmean}
 \Tr(AH^2)-\Tr\bigl(H\Omega(H)\bigr)
 \le\ip{Z}{(\T+2\Omega)^{-1}Z}_{\rm a}.
\end{equation}

Include the three fixed columns \(\sqrt{\varepsilon}\,e_i\) in
the list of \(\sqrt{w_j}\,v_j\). Thus \(A=\sum_j w_jv_jv_j^{\trans}\).
We will prove the slightly stronger version of~\eqref{eq:column}
that includes the terms \(w_j(v_j^{\trans}Hv_j)^2\) for the fixed
columns as well. Write
\[
 Hv_j=(v_j^{\trans}Hv_j)v_j+h_j,\qquad h_j\in\{v_j\}^{\perp}.
\]
Let \(B_j\) act on the plane \(\{v_j\}^{\perp}\subset\R^3\).
For a moving column it is the identity except in the unit direction
\(v_j^\perp\) chosen above, where its eigenvalue is
\(\kappa_j/(u_j+\kappa_j)\). For a fixed column take \(B_j=I\).
The difference between \(\Tr(AH^2)=\sum_j w_j\|Hv_j\|^2\) and the
augmented left side of~\eqref{eq:column} is then
\(\sum_j w_j\langle h_j,B_jh_j\rangle\). It suffices to bound the
right side of~\eqref{eq:logmean} by this sum.

For \(x\in\{v_j\}^{\perp}\), put
\(T_j x=v_jx^{\trans}-xv_j^{\trans}\). With the inner product
\(\ip{\cdot}{\cdot}_{\rm a}\), the adjoint satisfies \(T_j^*Y=-Yv_j\)
for skew-symmetric \(Y\). Expanding \(AH-HA\) gives
\(Z=\sum_j w_j T_jh_j\). We claim that on the skew-symmetric space
\begin{equation}\label{eq:wedge}
 \sum_j w_j T_j B_j^{-1} T_j^*
 =\T+2\diag_{i<k}\bigl(|R_{ik}|/\kappa_{ik}\bigr)\le\T+2\Omega.
\end{equation}
Indeed, \(T_j T_j^*Y=v_jv_j^{\trans}Y+Yv_jv_j^{\trans}\), so the
identity parts of \(B_j^{-1}\) give \(\T\) after summation.
The remaining part for column \(j\) is \(u_j/\kappa_j\) times the
projection onto \(v_j^\perp\). The matrix \(T_jv_j^\perp\) is a
signed unit vector in coordinate \(ik\) for our skew-symmetric
inner product. Thus the contribution in that coordinate is
\(w_j u_j/\kappa_j=2|R_{ik}|/\kappa_{ik}\). This proves the equality,
and~\eqref{eq:skew} gives the inequality.

Finally put \(Y=(\T+2\Omega)^{-1}Z\). Applying Cauchy--Schwarz
to \(Z=\sum_j w_j T_jh_j\) and using~\eqref{eq:wedge} gives
\begin{align*}
 |\ip{Z}{Y}_{\rm a}|^2
 &\le\left(\sum_j w_j\|B_j^{1/2}h_j\|^2\right)
    \left(\sum_j w_j\|B_j^{-1/2}T_j^*Y\|^2\right)\\
 &\le\left(\sum_j w_j\langle h_j,B_j h_j\rangle\right)\ip{Z}{Y}_{\rm a}.
\end{align*}
Since \(\ip{Z}{Y}_{\rm a}\ge0\), it is at most
\(\sum_j w_j\langle h_j,B_jh_j\rangle\). Substitution
in~\eqref{eq:logmean} gives the augmented estimate, hence
\eqref{eq:column}.

We have proved that the second derivative in~\eqref{eq:curv} is
nonpositive along every line in the positive orthant. Letting
\(\varepsilon\downarrow0\) in the concavity inequality proves
property~(2) for positive masses. Continuity of \(x\log x\) at
zero extends it to the closed orthant. This completes the proof
of Lemma~\ref{lem:six}.

\section{Variational framework and Gram-matrix comparison}\label{sup:setup}

For diagonal blocks, let \(z_j\) collect the \(j\)th diagonal entries
of all the \(Y_e\). Permuting rows and columns writes \(\K Y\) as a
direct sum of \(\K z_j\). Since \(\K\) is an isometry, the terms in
\(\log |z_j|^2\) cancel in~\eqref{eq:objective}, giving
\[
 J_0(Y)=\sum_{j:\,|z_j|>0}|z_j|^2 J_0(z_j/|z_j|),
 \qquad \sum_j|z_j|^2=|Y|^2 .
\]
This proves~\eqref{eq:scalar} for diagonal tuples. To prove
Lemma~\ref{lem:scalar} in general we will approach the supremum
over \emph{all} block sizes by tuples close to diagonal ones and
control the error uniformly in the size. The freedom to change
size lets us compare a tuple with a perturbation of two copies of it.

We follow the proof of the variational reduction of Adesso and
Fang~\cite[Theorem~10 and Apps.~D--G]{AF}. They treat four blocks
in a \(2\times2\) array with a separate positive semidefinite
variable. In part~\textup{(i)} we need arbitrary orthonormal
coefficients \(K_0,K_1\) and a Hermitian cost \(\cost\) that can
couple the two blocks. In part~\textup{(ii)} we have six positions
on a cycle and a diagonal cost. We describe both cases in the same
notation to show where these differences enter.

\subsection{Row--column incidence and link graph}

Add zeros so that every \(Y_e\) is \(n\times n\).
In Fig.~\ref{fig:cycle}, \(Y_e\) is the edge joining row \(i(e)\) to
column \(j(e)\). In case (i)
there is only one row and one column in this graph, regardless of the
sizes of \(K_0,K_1\). In case (ii) the edge \(ij\) has endpoints \(i,j\).
In both cases \(\K Y=\sum_e K_e\otimes Y_e\) with orthonormal
coefficients \(K_e\), taking \(K_{ij}=E_{ij}\) in case (ii).

We will compare blocks in the same row or column. To list the pairs,
draw a second graph \(\mathcal H\), now with one vertex for each \(Y_e\).
Join two blocks in the same row by a \emph{row link} and two in the
same column by a \emph{column link}. In part~\textup{(i)}, the two links
between \(Y_0\) and \(Y_1\) are distinct. In part~\textup{(ii)}
the graph is the cycle
\[
 12\xrightarrow{\rm col}32\xrightarrow{\rm row}31
 \xrightarrow{\rm col}21\xrightarrow{\rm row}23
 \xrightarrow{\rm col}13\xrightarrow{\rm row}12 .
\]
In either case deleting any one column link leaves a tree.

Write \(A_e=Y_eY_e^*\) and \(B_e=Y_e^*Y_e\). We use maps
\(SY=\sum_e M_e\otimes Y_e\) with \(\Tr(M_e^*M_f)=q_e\delta_{ef}\).
For the Hilbert--Schmidt adjoint \(S^*\), we have
\((S^*SY)_e=q_eY_e\), where \(q_e=0\) for unused blocks. Put
\begin{equation}\label{eq:Fs}
 F_S(Y)=G(SY)-\sum_e q_e G(Y_e).
\end{equation}
For example, \(J_0(Y)=F_{\K}(Y)-\ip{Y}{\cost Y}\) and all the \(q_e\)
for \(\K\) equal one. Each \(F_S\) is homogeneous of degree two since
the logarithms of the scale cancel. It is additive under direct sums
taken component by component. The same holds for \(\ip{Y}{\cost Y}\).

Here and below \(\op{\cdot}\) is the operator norm, \(\hs{\cdot}\) the
Hilbert--Schmidt norm and \(\trn{\cdot}\) the trace norm.

\subsection{Regularized objective functional}

We modify the objective in three ways, following~\cite[App.~D]{AF}.
The first makes the full matrix invertible when the individual
blocks are invertible. The second controls how small a Gram matrix
can be relative to its neighbor. The third lets us test each pair
separately.

\paragraph{Invertibility flag.}
We change the \(K_e\) slightly. Fix \(0<a<1/2\) and take
two auxiliary spaces with orthonormal bases indexed by the edges
and one extra symbol \(*\). Replace \(K_e\) by
\begin{equation}\label{eq:flags}
 K_e^{(a)}=K_e\otimes w_e v_e^*,\qquad
 w_e=\sqrt{1-a}\,e_*+\sqrt a\,e_e,\qquad
 v_e=\sqrt{1-a}\,f_*+\sqrt a\,f_e .
\end{equation}
Let \(S_a\) be the resulting isometry. In a compact singular value
decomposition \(K_e=L_e\Sigma_e R_e^*\), concatenate the columns of
\(L_e\otimes w_e\) to form \(L_a\), and those of \(R_e\otimes v_e\) to form \(R_a\).
Both \(L_a^*L_a\) and \(R_a^*R_a\) are at least \(aI\). For example,
\[
 \left\|\sum_e (L_e\otimes w_e)x_e\right\|^2
  =(1-a)\left\|\sum_e L_e x_e\right\|^2+a\sum_e\|x_e\|^2.
\]
With identity factors understood,
\[
 S_aY=L_a\left(\bigoplus_e \Sigma_e\otimes Y_e\right)R_a^* .
\]
We can restrict the two coefficient spaces to \(\ran L_a\) and \(\ran R_a\).
This removes only zero singular values. Each space has dimension
\(\sum_e\rank K_e\), so the restricted \(L_a,R_a\) are square and
invertible. Thus \(S_aY\) is invertible whenever every \(Y_e\) is.
In part~\textup{(ii)}, the left ranges associated with different
rows remain orthogonal, as do the right ranges associated with
different columns. In part~\textup{(i)} there is just one row and
one column.

\paragraph{Gram-comparison penalty.}
At a row shared by \(e,f\), an eigenvector of \(A_e\) with a small
eigenvalue could have a large expectation in \(A_f\). We add a term
to control how often this happens. The same issue arises for \(B_e,B_f\)
at a column. Fix \(\alpha=1/64\). We only need \(0<\alpha<1/32\).
At each row link take the pair \((A_e,A_f)\),
and at each column link the pair \((B_e,B_f)\). Sum over both orders
of every pair. Put \(m(D,E)=g(D+E)-g(D)-g(E)\) and
\begin{equation}\label{eq:penalty}
 P(Y)=\sum_{(D,E)}\int_0^1 m(D,tE)t^{-1-\alpha}\dd t .
\end{equation}
For \(D,E>0\) the gradient in \(D\) is \(\log(D+E)-\log D\ge0\).
By symmetry and continuity \(m\) is increasing in both arguments even
at singular matrices. For \(d=\Tr D\), \(e'=\Tr E\), concavity of entropy gives
\begin{equation}\label{eq:mix}
 0\le m(D,E)\le\phi(d+e')-\phi(d)-\phi(e').
\end{equation}
For each integrand, \(m(D,tE)=F_S(Y)-t\log t\,\Tr E\) with
\(S\) the horizontal concatenation \([Y_e,\sqrt t\,Y_f]\) at a row link
or the vertical concatenation at a column link.

\paragraph{Pairwise variational probes.}
In each test, \(r\) controls how much we mix two blocks, and \(c\)
sets their relative weights. In Section~\ref{sup:freq} we will
differentiate in \(r\) and take a Fourier transform in \(c\).

Fix an ordering \((e,f)\) of each link. For \(c\in\R\), \(0<r<1/2\) let
\(u,v>0\), \(u^2+v^2=1\), \(u/v=e^{c/2}\). At a row link and a column link,
respectively, use
\begin{align}
 S_{\rm r}Y&=G_r\diag(uY_e,vY_f),
 &G_r&=\begin{pmatrix}1&r\\0&1\end{pmatrix},\label{eq:rprobe}\\
 S_{\rm c}Y&=\diag(uY_e,vY_f)V_r,
 &V_r&=\begin{pmatrix}1&r\\r&1\end{pmatrix}^{1/2}.\label{eq:cprobe}
\end{align}
The \(2\times2\) matrices act on the block labels. The nonzero weights
in~\eqref{eq:Fs} are \((u^2,(1+r^2)v^2)\) for \(S_{\rm r}\) and \((u^2,v^2)\)
for \(S_{\rm c}\). For each link take the corresponding map \(S\) and set
\[
 Q(Y)=\sum_{\text{links}}\int_{\R}\int_0^{1/2}
          F_S(Y)\dd r\,e^{-|c|}\dd c .
\]
For \(0<\epsilon\le1\) we maximize
\begin{equation}\label{eq:reg}
 J(Y)=F_{S_a}(Y)-\ip{Y}{\cost Y}+\epsilon\bigl(P(Y)+Q(Y)\bigr).
\end{equation}

\subsection{Uniform approximation and boundedness}

We check that
\begin{equation}\label{eq:close}
 |J(Y)-J_0(Y)|\le o_{a,\epsilon\downarrow0}(1)\,|Y|^2
 \qquad\text{uniformly in }n.
\end{equation}
All terms in \(J\) are homogeneous of degree two and additive
under direct sums. For \(P\) this follows from
\(m(bD,bE)=b\,m(D,E)\) for \(b\ge0\). They are also invariant under
\(Y_e\mapsto L_{i(e)}Y_e R_{j(e)}^*\) for unitary \(L_i,R_j\).
Indeed, only blocks with a common left or right action are mixed
on that side. In the cost term, \(\cost_{ef}\ne0\) requires the
same row \emph{and} the same column.

Take \(|Y|=1\). In~\eqref{eq:penalty}, \(m(D,tE)=O(t(1+|\log t|))\)
by~\eqref{eq:mix}, so \(P\) stays bounded. For \(S_{\rm r}\) set the
off-diagonal blocks of the right Gram matrix to zero. This leaves
\(q_eB_e,q_fB_f\) on the diagonal. For \(S_{\rm c}\) do the same to the
left Gram matrix, leaving \(q_eA_e,q_fA_f\). In both cases we have
averaged the matrix and its conjugate by \(\diag(I,-I)\).
This changes \(g\) by at most the trace times \(\log 2\). On the diagonal
the terms \(q_eG(Y_e)\) cancel in \(F_S\). The remaining terms
\(\phi(q_e)\hs{Y_e}^2\) are bounded, so \(Q\) is bounded too.

Before restricting the coefficient spaces, compare \(S_aY\) with
\(\K Y\) embedded using
\(e_*f_*^*\) for every edge. As unit vectors they are \(O(\sqrt a)\)
apart. Take their left Gram matrices. Tracing out the row index of
the coefficients gives \(\sum_e A_e\) for both, by orthonormality.
So we can subtract \(S(\sum_e A_e)\) from both entropies. We now need
only the difference of two conditional entropies with a first
system of fixed dimension \(d\).

For completeness, let \(\rho,\sigma\) be the two states and
\(\delta=\trn{\rho-\sigma}/2=O(\sqrt a)\). If \(\delta>0\), normalize
the positive and negative parts of \(\rho-\sigma\) to get states
\(\rho_+\) and \(\rho_-\). We can then express the same state in two ways,
\[
  \frac{\rho+\delta\rho_-}{1+\delta}
   =\frac{\sigma+\delta\rho_+}{1+\delta}.
\]
For a binary mixture with probabilities \(p,1-p\), the joint entropy
exceeds the average by an amount in \([0,h(p)]\). The same holds for
the marginal entropy, so the conditional entropy differs from its
average by at most \(h(p)\). Applying this on the two sides of the last
display and using \([-\log d,\log d]\) as the range of the conditional
entropy bounds its change from \(\rho\) to \(\sigma\) by
\[
 2\delta\log d+2(1+\delta)h\bigl(\delta/(1+\delta)\bigr).
\]
This proves~\eqref{eq:close}. To bound \(J_0\) itself, apply
\eqref{eq:mix} successively, writing \(p_e=\Tr A_e\). For \(m\)
blocks of total squared norm one,
\[
 0\le g\Bigl(\sum_e A_e\Bigr)-\sum_e g(A_e)
 \le -\sum_e p_e\log p_e\le\log m .
\]
The difference between \(G(\K Y)\) and \(g(\sum_e A_e)\) has
absolute value at most \(\log d\) by the same conditional entropy
bound. Hence \(|J_0(Y)|\le\log m+\log d+\op{\cost}\).

Fix \(0<a<1/2\) and \(0<\epsilon\le1\). Define
\[
 c_n=\max\{J(Y): |Y|=1,\ Y_e\in\C^{n\times n}\},\qquad
 c_*=\sup_{n\ge1}c_n .
\]
The maximum exists by continuity and the integral bounds just proved.
We have \(c_*<\infty\). We will prove \(c_*=c_1\). The bounds
in~\eqref{eq:Tbound} and~\eqref{eq:tail} must hold for all \(n\)
with constants depending only on \(a,\epsilon,\alpha\), the \(K_e\)
and \(\cost\). To derive them we first take local limits at a
fixed maximizer.

\subsection{Gram-matrix comparison along links}\label{sup:compare}

Suppose two blocks share a row. We want to compare
\(Y_eY_e^*\) and \(Y_fY_f^*\) in both directions. For a shared column we
need the same comparison for \(Y_e^*Y_e\) and \(Y_f^*Y_f\). In this section
\(D,E\) denote either pair, in either order. We will prove that
\[
 \Tr(E-RD)_+\le C R\exp(-c R^\alpha),\qquad R\ge2,
\]
at each fixed-size maximum. Here \(X_+\) is the positive part of
a Hermitian matrix \(X\). This estimate will let us arrange \(E\le RD\)
on all links at once by adding a small amount to each Gram matrix.

\paragraph{Equality of kernels and reduction to invertible blocks.}

Take a tuple attaining \(c_n\). If \(Y_e\) is singular, choose unit
vectors \(x\in\ker Y_e^*\) and \(y\in\ker Y_e\). Replace \(Y_e\) by
\(Y_e\pm sxy^*\), leaving the other blocks alone. Write \(Y_\pm\) for
the two tuples. In both, \(A_e,B_e\) increase by \(s^2xx^*,s^2yy^*\).
By homogeneity, \(J-c_n|Y|^2\) is nonpositive at both tuples.
We average it over the two signs.

Take \(S=S_a,S_{\rm r}\) or \(S_{\rm c}\).
The mean of the two left Gram matrices of \(SY_\pm\) is
\(X+s^2R\), where \(X=(SY)(SY)^*\) and \(R\ge0\) has bounded rank and
trace \(q_e\). By convexity of \(g\) and~\eqref{eq:mix},
\[
 \tfrac12\bigl(G(SY_+)+G(SY_-)\bigr)
 \ge g(X+s^2R)\ge g(X)+q_e s^2\log s^2+s^2g(R).
\]
The change in \(q_eG(Y_e)\) is exactly \(q_e s^2\log s^2\).
Thus \(F_S\) drops by at most \(O(s^2)\) on average, uniformly in \(c,r\).
The two quadratic terms in \(J-c_n|Y|^2\) change by \(O(s^2)\) on average.

Now consider \(P(Y)\). If \(x\notin\ker A_f\) at a row link,
\(m(A_e,tA_f)\) increases by
at least a positive constant times \(s^2|\log s^2|\) on \(1/2\le t\le1\)
for \(s\) small. In fact, for \(P=A_e+tA_f\) the coefficient of
\(s^2\log s^2\) in \(g(P+s^2xx^*)-g(P)\) is
\(\|\Pi_{\ker P}x\|^2<1\), whereas it is one for \(P=A_e\).
To see the coefficient, split off \(\ker P\). The old positive
eigenvalues change by \(O(s^2)\). Put \(u=\Pi_{\ker P}x\).
If \(u=0\), the zero eigenvalues remain unchanged. Otherwise,
restrict to \(\ran P\oplus\C u\). By the min--max principle,
the unique eigenvalue \(\lambda_s\) emerging from zero is
\(O(s^2)\). Taking the Schur complement of the positive block
in \(P+s^2xx^*-\lambda_s I\) gives
\[
 \lambda_s=s^2\|u\|^2+O(s^4).
\]
For \(1/2\le t\le1\), the kernel is \(\ker A_e\cap\ker A_f\)
and \(P\ge A_e+A_f/2\). Thus the gap above zero is uniform in
\(t\) at this maximizer. The gap may depend on the
maximizer, as may the range of admissible \(s\). All other contributions to
\(P(Y)\) are nondecreasing.
This contradicts maximality. The column argument with \(y\) is identical.
Interchanging \(e,f\) proves equality of the left kernels within each
row and of the right kernels within each column.

Thus neighboring blocks have the same rank. Since the graph is
connected and \(|Y|=1\), all blocks have the same positive rank.
Deleting these kernels separately in each row and column leaves
invertible square blocks of common order. The objective is preserved
under independent choices of unitary bases for each row and column.
For \(\ip{Y}{\cost Y}\) this holds because \(\cost_{ef}=0\) unless \(e,f\)
share both endpoints. Padding back with zeroes shows that the reduced tuple is
still a maximizer at its new order.

\paragraph{Uniform operator bound on the penalty gradient.}

For positive definite neighbors define
\begin{equation}\label{eq:T}
 T_D(E)=\int_0^\infty\bigl(\log(D+tE)-\log D\bigr)w(t)\dd t,\qquad
 w(t)=t^{-1-\alpha}\min(1,t^{2\alpha-1}).
\end{equation}
This is the gradient in \(D\) of the two terms for one link. Indeed,
by \(m(E,tD)=t\,m(D,E/t)\) their sum is
\[
 \int_0^1\frac{m(D,tE)+m(E,tD)}{t^{1+\alpha}}\dd t
       =\int_0^\infty m(D,tE)w(t)\dd t .
\]
Near any fixed pair of positive definite matrices, \(m(D,tE)\) and
its first two derivatives in \(D,E\) are \(O(t(1+|\log t|))\) as \(t\) tends
to zero. Indeed, \(g(D+tE)-g(D)\) and its first two derivatives
are \(O(t)\) there, and \(g(tE)=t g(E)+t\log t\,\Tr E\). This
justifies differentiating inside~\eqref{eq:penalty}. The size of
the neighborhood and the constants in these local estimates may
depend on \(D,E\). We now prove the uniform bound
\begin{equation}\label{eq:Tbound}
 0\le T_D(E)\le C_0 I
\end{equation}
for every maximizer after the common kernels have been removed.
We first bound the derivative on a short interval of eigenvalues
of \(D\). We then bound the terms between different intervals.

Take singular bases for \(Y_e\) so that \(Y_e=D^{1/2}\), and let \(T_L,T_R\)
be the derivatives~\eqref{eq:T} for its row and column neighbors in
these bases. Both are positive semidefinite. Let \(\Pi\) be a spectral
projection of \(D\) for \([\lambda,5\lambda/4]\), \(\xi\) a unit vector in
its range and \(p=\xi\xi^*\). Write \(Y_\pm\) for the tuples obtained by replacing \(Y_e\) by
\(D^{1/2}(I\pm\ii sp)\). The left Gram matrix gains
\(s^2D^{1/2}pD^{1/2}\). The right one gains \(\pm sZ+s^2pDp\) with
\(Z=\ii[D,p]\). The coefficient of \(s^2\) in the average of \(P(Y_\pm)\) is at least
\begin{equation}\label{eq:band}
 \ip{D^{1/2}\xi}{T_L D^{1/2}\xi}
  +\ip{\xi}{D\xi}\ip{\xi}{T_R\xi}
  -\Tr T_R ZD^{-1}Z .
\end{equation}
Indeed, with \(R_z=(D+zI)^{-1}\) and \(U_z=(D+tE+zI)^{-1}\),
the negative second derivative in direction \(Z\) has integrand
\[
 \Tr(R_z ZR_z Z-U_z ZU_z Z)
    \le 2\Tr (R_z-U_z)ZD^{-1}Z .
\]
Expand the difference in the two resolvent factors, then use
\(0\le U_z\le R_z\le D^{-1}\) and integrate in \(z,t\).
The Taylor coefficient includes a factor \(1/2\).

We now bound the possible decrease in the other terms of
\(J-c_n|Y|^2\) by \(C_1s^2\ip{\xi}{D\xi}+o(s^2)\) on average.
Write \(M_e\) for the coefficient of \(Y_e\) in \(S=S_a,S_{\rm r}\)
or \(S_{\rm c}\). We have \(\Tr M_eM_e^*=q_e\) and
\begin{equation}\label{eq:framelow}
 (SY)(SY)^*\ge a\, M_e M_e^*\otimes D .
\end{equation}
For \(S_a\) use \(R_a^*R_a\ge aI\) in the factorization in
Section~\ref{sup:setup} following~\eqref{eq:flags}.
For \(S_{\rm r}\) the right factor is the identity, and for \(S_{\rm c}\)
we have \(V_r^2\ge I/2\). Write \(X=(SY)(SY)^*\) and
\(T=M_eM_e^*\otimes D^{1/2}pD^{1/2}\). The average of the two full
Gram matrices at \(Y_\pm\) is \(X+s^2T\). By convexity,
\[
 \tfrac12\sum_\pm G(SY_\pm)\ge g(X+s^2T)
                \ge g(X)+s^2\Tr T(I+\log X).
\]
If \(q_e=0\), the map omits this block and \(F_S\) stays fixed.
For \(q_e>0\), add
\(\delta I\) to both sides of~\eqref{eq:framelow}, take logarithms,
and pair with \(T\). Since
\(\supp T\subseteq\supp(M_eM_e^*\otimes D)\),
we can let \(\delta\downarrow0\) on this support. The part with
\(I+\log D\) cancels the derivative of \(q_e G(Y_e)\) with respect
to \(s^2\). The remaining coefficient is at least
\[
 \Tr\bigl(M_eM_e^*\log(a M_eM_e^*)\bigr)\,\ip{\xi}{D\xi}.
\]
The trace is bounded below uniformly since \(M_e\) has fixed size
and bounded norm. We may integrate the bound before taking \(s\to0\). In the term
\(q_eG(Y_e)\) only \(q_e\) depends on \(c,r\). Averaging over both signs gives the same type of bound for the
two quadratic terms since \(\hs{D^{1/2}p}^2=\ip{\xi}{D\xi}\).

Maximality bounds \(\epsilon\) times~\eqref{eq:band} from above by
\(C_1\ip{\xi}{D\xi}\). As \(Z=\Pi Z\Pi\) and
\(\hs{Z}\le 2\op{(D-\lambda I)\Pi}\le\lambda/2\), the last trace
in~\eqref{eq:band} is at most \(\lambda\op{\Pi T_R\Pi}/4\). Choose
\(\xi\) first to maximize \(\ip{\xi}{T_R\xi}\) on the band. This bounds
\(\op{\Pi T_R\Pi}\) uniformly. Varying \(\xi\) and using invertibility
of \(D^{1/2}\) on the band gives the same bound for \(\op{\Pi T_L\Pi}\).

\paragraph{Combining spectral bands.}
The resolvent identity gives
\begin{align}
 T_D(E)&=\int_0^\infty R_z M_z R_z\dd z,\nonumber\\
 M_z&=E^{1/2}\left(\int_0^\infty
 t w(t)\bigl(I+tE^{1/2}R_z E^{1/2}\bigr)^{-1}\dd t\right)E^{1/2}.
 \label{eq:resM}
\end{align}
The matrices \(M_z\) increase with \(z\). Also
\(M_{b\lambda}\le b^{1-\alpha}M_\lambda\) for \(b\ge1\). Use
\(R_{b\lambda}\ge R_\lambda/b\), substitute \(t=bs\), and note
\(w(bs)\le b^{-1-\alpha}w(s)\).

Use disjoint bands \([\lambda,5\lambda/4)\) with \(\lambda=(5/4)^j\),
\(j\in\mathbb Z\), and projections \(\Pi_\lambda\). Integrating only
over \(z\in[\lambda,2\lambda]\) shows that
\(\op{\Pi_\lambda M_\lambda\Pi_\lambda}\le C_2\lambda\).
Indeed, if the band is nonempty, let \(v\) be a unit eigenvector of
the compression of \(M_\lambda\) for its largest eigenvalue \(\mu_*\).
For \(z\in[\lambda,2\lambda]\), the vector \(R_zv\) stays in the band
and \(\ip{v}{R_zv}\ge4/(13\lambda)\). Since the compression of
\(M_\lambda\) dominates \(\mu_* vv^*\), the band estimate gives
\[
 C\ge\ip{v}{T_D(E)v}
   \ge\int_\lambda^{2\lambda}\ip{R_zv}{M_zR_zv}\dd z
   \ge \mu_*\int_\lambda^{2\lambda}|\ip{v}{R_zv}|^2\dd z
   \ge\frac{16\mu_*}{169\lambda}.
\]
Using the growth estimate in~\eqref{eq:resM} now gives
\[
 \op{\Pi_\lambda R_z M_z R_z\Pi_\lambda}
 \le\frac{C_3}{\lambda}\min\{1,(\lambda/z)^{1+\alpha}\}.
\]
By positivity a cross block is bounded by the geometric mean of the
two diagonal bounds. Integrating over \((0,\lambda),(\lambda,\mu)\) and
\((\mu,\infty)\) for \(\lambda\le\mu\) gives
\[
 \op{\Pi_\lambda T_D(E)\Pi_\mu}\le C_4(\lambda/\mu)^{\alpha/2}.
\]
The block norm matrix has bounded row and column sums by a geometric
series. The Schur test proves~\eqref{eq:Tbound}.

\paragraph{Exponential tail decay and iterative repair.}

We now know that the integral in~\eqref{eq:T} is bounded even
when \(D\) has very small eigenvalues. We will use the part of the
integral where \(t\) is close to \(1/R\) to bound \(\Tr(E-RD)_+\).

For \(R\ge2\) put \(T=E/R\), \(H=D+T\), \(L=(T-D)_+\),
\(\tau(R)=\Tr L\) and \(\Pi=\supp L\), identifying a support with its
projection here. Integrating~\eqref{eq:T} just from \(1/R\) to \(2/R\) gives
\begin{equation}\label{eq:tau}
 C_0\tau(R)\ge c R^\alpha\Tr L(\log H-\log D).
\end{equation}
To see how large the trace on the right is, take a unit
eigenvector \(Lx=dx\) with \(d>0\). Then \((T-D)x=dx\), so
\(2Tx=(H+dI)x\). For \(0<z<d\) we get
\[
 \ip{x}{(H+zI)^{-1}Tx}
  =\tfrac12+\tfrac{d-z}{2}\ip{x}{(H+zI)^{-1}x}\ge\tfrac12.
\]
On the other hand, the resolvent bound
\[
 (D+zI)^{-1}-(H+zI)^{-1}\ge(H+zI)^{-1}T(H+zI)^{-1}
\]
follows by factoring out \(H+zI\) and using \((I-U)^{-1}\ge I+U\)
for \(0\le U<I\). Cauchy--Schwarz applied to \(T^{1/2}x\) and
\(T^{1/2}(H+zI)^{-1}x\) now gives
\[
 \ip{x}{(\log H-\log D)x}\ge
 \int_0^d \frac{1}{4\ip{x}{Tx}}\dd z=\frac{d}{4\ip{x}{Tx}} .
\]
Multiply by \(d\) and sum over an orthonormal eigenbasis of \(\ran\Pi\).
A second use of Cauchy--Schwarz gives, whenever \(\tau(R)>0\),
\[
 \Tr L(\log H-\log D)\ge\frac{\tau(R)^2}{4\Tr\Pi T}.
\]

The denominator has a useful interpretation. Since
\(\tau(R)=\max_{0\le P\le I}\Tr P(E/R-D)\), the function \(\tau\) is
locally Lipschitz. At a point of differentiability, keep the maximizing
\(P=\Pi\) fixed and differentiate. The two functions agree there and
the maximum lies above the fixed choice on both sides. Hence
\(-R\tau'(R)=\Tr\Pi T\). Substitution in~\eqref{eq:tau} gives
\(-(\log\tau)'\ge c'R^{\alpha-1}\) almost everywhere while \(\tau>0\).
Since \(\tau(2)\le1\) and \(\tau\) is nonincreasing, integration gives
\begin{equation}\label{eq:tail}
 \Tr(E-RD)_+\le C R\exp(-c'' R^\alpha).
\end{equation}

From now on \(M\) is a number that we will send to infinity.
The block size may depend on \(M\). We write
\(\mathcal P\) for a polynomial bound in \(M\). We write \(b=\mathfrak r\) if
\(|b|\le C_k M^{-k}\) for every fixed \(k>0\). In inequalities
\(\mathfrak r\) denotes a nonnegative error of this size. These bounds
may change from line to line. In particular
\(\mathcal P\mathfrak r=\mathfrak r\) and \(|\mathfrak r|^\beta=\mathfrak r\)
for fixed \(\beta>0\).

We can now choose \(n\) with \(c_n>c_*-e^{-M}\). Take a maximizer,
remove the common kernels and write \(Y_e=A_e^{1/2}U_e\) with \(U_e\)
unitary. Call this tuple \(Y^0\). We want to increase each \(A_e\)
just enough to make the comparisons hold on every link at once.
To compare the \(A_e\) on a column we must first change bases. For a link
from \(f\) to \(e\) put
\begin{equation}\label{eq:Vef}
 V_{ef}=I\ \text{on a row link},\qquad
 V_{ef}=U_eU_f^*\ \text{on a column link}.
\end{equation}
The link is understood in the notation, even for the two parallel
links. Put \(R=M^2\) and solve for positive semidefinite \(Z_e\) by
\begin{equation}\label{eq:repair}
 Z_e=\sum_{f\sim e}(V_{ef} A_f V_{ef}^*/R-A_e)_+
          +R^{-1}\sum_{f\sim e}V_{ef}Z_f V_{ef}^* .
\end{equation}
We count each link separately. In particular the pair \(0,1\)
occurs twice in case (i). In the norm \(\sum_e\trn{Z_e}\) the linear
part on the right has norm at most \(2/R\). For \(R>2\) we can start
with zero and iterate. The iterates are positive semidefinite
and converge to a solution. On a column link the first term is a conjugate of
\((B_f/R-B_e)_+\). Thus~\eqref{eq:tail} gives \(\sum_e\Tr Z_e=\mathfrak r\).
Replace each \(Y_e^0\) by \((A_e+Z_e)^{1/2}U_e\). The squared
Hilbert--Schmidt distance for that block is
\[
 \hs{(A_e+Z_e)^{1/2}-A_e^{1/2}}^2
 =\Tr Z_e+2\Tr A_e-2\Tr\bigl((A_e+Z_e)^{1/2}A_e^{1/2}\bigr)
 \le\Tr Z_e,
\]
by operator monotonicity of the square root.
From here on, \(Y\) and its Gram matrices refer to the new tuple.
We have \(|Y-Y^0|=\mathfrak r\) and
\begin{equation}\label{eq:compare}
 |Y|^2=1+\mathfrak r,\qquad V_{ef}A_fV_{ef}^*\le M^2A_e
 \quad\text{in both directions on every link}.
\end{equation}
For the inequality, keep just the two terms for that link
in~\eqref{eq:repair} and use \(X_+\ge X\). This change can lower the
objective slightly. We control its effect on the variations next.

\section{Two-copy variations and the probe estimate}\label{sup:var}

Our goal is to obtain a separate estimate for each link.
The first variation of \(J\) involves a sum over the links.
Following Adesso and Fang~\cite[App.~E]{AF}, we vary two copies of
the tuple at different scales. Integrating the second variation
over the relative scale will turn this sum into a sum of squares.

Choose one matrix \(N_i\) for each row and one \(W_j\) for each column.
Write \(N_e=N_{i(e)}\) and \(W_e=W_{j(e)}\). They may be non-Hermitian.
We assume
\begin{equation}\label{eq:compat}
 \op{N_e}+\op{W_e}+\op{A_e^{-1/2}N_e A_e^{1/2}}\le\mathcal P,
 \qquad \hs{N_eY_e-Y_eW_e}=\mathfrak r .
\end{equation}
We vary \(Y_e\) in the direction \(D_e=N_eY_e\). When convenient we
can use \(Y_eW_e\) instead, provided we bound the error.
Define a self-adjoint operator on tuples by
\[
 (\Om Z)_e=(\log A_e)Z_e-Z_e\log B_e.
\]
Each map used to define \(J\) respects these multiplications,
\begin{equation}\label{eq:module}
 S(N_e Z_e)_e=\widehat N SZ,\qquad
 S(Z_e W_e)_e=(SZ)\widehat W .
\end{equation}
A hat indicates that we repeat the corresponding matrix on each of its block
labels. This works because \(S\) mixes rows only if they share the same
\(N_i\), and columns only if they share the same \(W_j\). Apply these
identities to \(N_i^*,W_j^*\) and take adjoints to get the rules for \(S^*\).
The matrix \(\cost\) commutes with both actions since \(\cost_{ef}\) can be
nonzero only if \(e,f\) share both endpoints.

Write \([H,N]=HN-NH\). The next lemma is the estimate we need.

\begin{lemma}\label{lem:probe}
Take the sequence constructed in~\eqref{eq:repair}--\eqref{eq:compare}
and any \(N_i,W_j\) satisfying~\eqref{eq:compat}. On each link, take
\(S=S_{\rm r}\) or \(S_{\rm c}\) according to its type. Then
\begin{equation}\label{eq:probe}
 \int_{\R}\!\int_0^{1/2}
 \hs{[\log((SY)(SY)^*),\widehat N]SY-S\Om D}^{\,2}
       \dd r\,e^{-|c|}\dd c=\mathfrak r .
\end{equation}
The conclusion is uniform when the bounds in~\eqref{eq:compat} are uniform.
\end{lemma}

\subsection{Uniform gradient bounds and regularized first variation}

A block can have very small singular values, so we cannot bound the
logarithms separately. We estimate their difference. Put
\(\Gamma(V)=(\log VV^*)V=V\log(V^*V)\) with value zero on zero singular
values. Differentiation with the real part of the trace pairing gives
\begin{equation}\label{eq:grad}
 \tfrac12\nabla F_S(Y)
    =S^*\left(\Gamma(SY)-S(\Gamma(Y_e))_e\right).
\end{equation}
This also holds at singular matrices, since \(x^2\log x^2\) is continuously
differentiable at zero. On each fixed-radius ball these gradients are
bounded and \(1/2\)-H\"older with constants independent of \(n\) and of
all map parameters \(c,r,t\).

To check uniformity, put \(V=\bigoplus_e(I_{\rank M_e}\otimes Y_e)\).
The compact singular value decompositions of the \(M_e\) give
\(SY=LVR^*\), as in the construction following~\eqref{eq:flags}.
The number of copies and the norms of \(L,R\) are uniformly bounded
because the coefficient spaces are fixed and the \(M_e\) are bounded.
The same factors give \(S(\Gamma(Y_e))_e=L\Gamma(V)R^*\), since
\(\Gamma\) respects direct sums. It also respects adjoints. We can treat the two factors one at a time,
and \(\Gamma(bV)=b\Gamma(V)+b\log(b^2)V\) for \(b>0\) handles rescaling.
Thus we only need to bound \(\Gamma(LV)-L\Gamma(V)\) for a contraction \(L\). Let \(V_1=LV\),
\(X=V_1V_1^*\) and \(T=V^*V\). The derivative at \(t=0\) of
\[
       X^{-\ii t} V_1 T^{\ii t}
\]
is \(-\ii(\Gamma(V_1)-L\Gamma(V))\). Use the identity on kernels for
imaginary powers. In the eigenbases of \(X,T\), the weights
\(|(V_1)_{xy}|^2\) vanish if \(xy=0\). Their moments of \(x/y\) and \(y/x\)
are each bounded by \(\Tr T\). For the first use
\(V_1 T^+V_1^*\le I\) from \(V_1^*V_1\le T\), and for the second use
\(V_1^*X^+V_1\le I\), with \(+\) denoting the pseudoinverse.
Since \(|\log u|^4\le C(u+u^{-1})\), the first two derivatives are
uniformly bounded in Hilbert--Schmidt norm.

For \(|t|\le1\) the map \(V\mapsto V(V^*V)^{\ii t}\) is uniformly Lipschitz
in that norm. Apply \(x\mapsto x|x|^{2\ii t}\), zero at zero, to the
Hermitian dilation \(\left(\begin{smallmatrix}0&V\\V^*&0\end{smallmatrix}\right)\).
On either half-line this function has derivative of modulus
\(\sqrt{1+4t^2}\), and it is continuous across zero. Taking
matrix entries in the eigenbases of the two dilations and summing
squares gives the same Lipschitz bound for the dilations in
Hilbert--Schmidt norm. The distance between the dilations is
\(\sqrt{2}\,\hs{V-V'}\). Taking the upper right block therefore gives
\[
 \hs{V(V^*V)^{\ii t}-V'(V'^*V')^{\ii t}}
 \le \sqrt{2(1+4t^2)}\,\hs{V-V'} .
\]
To compare \(X^{-\ii t}V_1 T^{\ii t}\) for two inputs, use
\(V_1T^{\ii t}=L(VT^{\ii t})\) for the right factor. For the left
factor use
\[
 \hs{(X^{-\ii t}-(X')^{-\ii t})V_1'}
 \le \hs{V_1'-V_1}+
     \hs{X^{-\ii t}V_1-(X')^{-\ii t}V_1'} .
\]
Both terms are bounded by a constant times \(\hs{V-V'}\) by the same
Lipschitz estimate. For a step \(0<h\le1\) the error in passing from a
difference quotient to the derivative is \(O(h)\), by the bound on
the second derivative. Thus the two derivatives differ by
\(O(h+\hs{V-V'}/h)\). Choose \(h=\hs{V-V'}^{1/2}\) for positive distances up
to one. For larger distances use boundedness.

\paragraph{Regularizing the concatenations.}

The concatenation \([Y_e,\sqrt t\,Y_f]\) has a kernel even if \(Y_e\)
and \(Y_f\) are invertible. The same problem occurs on the other side
for a column link. We can avoid both kernels by averaging two signs.

For now let \(0<\ell<1/2\). In the definition of \(P\) keep only
\(\ell\le t\le1\). On this interval set
\[
 D_t=\diag(Y_e,\sqrt t\,Y_f),\qquad
 R_\ell=\begin{pmatrix}1&1-2\ell\\0&2\sqrt{\ell(1-\ell)}\end{pmatrix}.
\]
In each integrand replace the concatenation by
\[
 S_\ell Y=R_\ell D_t\quad\text{on a row link},\qquad
 S_\ell Y=D_t R_\ell^*\quad\text{on a column link}.
\]
At \(\ell=0\) this just pads the concatenation with zeroes. The weights
in~\eqref{eq:Fs} stay equal to \(1,t\). The matrix \(R_\ell^*R_\ell\) has
diagonal entries one and off-diagonal entries \(1-2\ell\). Its eigenvalues
are \(2\ell\) and \(2(1-\ell)\).

Let \(T_\ell\) be the right Gram matrix of \(S_\ell Y\) on a row link,
or its left Gram matrix on a column link. With \(U=\diag(I,-I)\) we have
\[
 T_\ell=(1-\ell)T_0+\ell U T_0 U^*.
\]
By concavity and the entropy bound for a binary mixture,
\[
 0\le F_{S_0}(Y)-F_{S_\ell}(Y)\le(\Tr T_0)h(\ell).
\]
Thus both changes to \(P\) can only lower the objective. After subtracting
\(c_*|Y|^2\) we obtain, in every block size,
\begin{equation}\label{eq:Jl}
 \mathcal J_\ell(Y)=\int F_S(Y)\dd\lambda(S)-\ip{Y}{\cost_\ell Y}\le 0.
\end{equation}
Here \(\lambda\) gives weight one to \(S_a\). The maps \(S_{\rm r},S_{\rm c}\)
and \(S_\ell\) have the weights in~\eqref{eq:reg}, with \(t\ge\ell\).
The total mass is \(O(\ell^{-\alpha})\).
The quadratic terms give a bounded matrix \(\cost_\ell\). More explicitly,
\[
 \ip{Y}{\cost_\ell Y}=\ip{Y}{\cost Y}+c_*|Y|^2+
 \epsilon\sum_{(e,f)}\hs{Y_f}^2\int_\ell^1 t^{-\alpha}\log t\dd t ,
\]
where \((e,f)\) runs through both orders of every link.

On a ball of fixed radius, the total error in replacing \(J-c_*|Y|^2\)
by \(\mathcal J_\ell\) is, by~\eqref{eq:mix},
\[
 O\bigl(\ell^{1-\alpha}(1+|\log\ell|)+\ell^{-\alpha}h(\ell)\bigr)
   =O(\ell^{7/8}).
\]
The new maps have bounded factors, so the proof of~\eqref{eq:grad}
gives the same gradient bounds for them. The gradient bounds justify differentiation
under the integral, since \(\lambda\) has finite mass for fixed \(\ell\).
Thus \(\mathcal J_\ell\) is Lipschitz with constant \(O(\ell^{-\alpha})\)
independent of the block size. Uniform convergence as \(\ell\)
tends to zero shows that \(J\) is uniformly continuous on this ball.

\paragraph{Choice of the cutoff.}
Two errors are already present. We changed the maximizer \(Y^0\) to \(Y\),
and \(N_eY_e\) may differ slightly from \(Y_eW_e\).
Take \(\ell\) large enough to cover both errors,
\begin{equation}\label{eq:chooseell}
 \ell=e^{-M}+|Y-Y^0|+\max_e\hs{N_eY_e-Y_eW_e}.
\end{equation}
Then \(\ell=\mathfrak r\) and \(|\log\ell|\le M\) for large \(M\).
We keep \(\ell\) fixed in all variations below, including those
that double the block size.

At \(Y^0\) we have \(J(Y^0)=c_n>c_*-e^{-M}\). Passing to
\(\mathcal J_\ell\) costs \(O(\ell^{7/8})\) after subtracting \(c_*\).
Moving from \(Y^0\) to \(Y\) costs at most \(O(\ell^{-\alpha}|Y-Y^0|)\)
by the gradient bound. Consequently
\begin{equation}\label{eq:nearly}
 0\ge \mathcal J_\ell(Y)\ge -O(\ell^{7/8}),\qquad
 |\nabla\mathcal J_\ell(Y)|=\mathfrak r .
\end{equation}
For the second estimate take a step of length \(\ell^{1/2}\) in the
direction of the gradient, if it is nonzero. The result cannot exceed
zero by~\eqref{eq:Jl}. The H\"older bound on the gradient then gives
\[
 |\nabla\mathcal J_\ell(Y)|
 \le O(\ell^{7/8-1/2}+\ell^{1/4-\alpha})=\mathfrak r .
\]

\paragraph{Differences of logarithms.}

For each \(S\) in~\eqref{eq:Jl} write
\begin{equation}\label{eq:sm}
 V=SY,\quad X=VV^*,\quad T=V^*V,\quad H=\log X,\quad L=\log T,
 \qquad \Ls_S Z=HZ-ZL .
\end{equation}
To see why the logarithms exist, write
\begin{equation}\label{eq:factors}
 V=P_S\left(\bigoplus_{e\ {\rm used}}\Delta_e\otimes Y_e\right)Q_S^* .
\end{equation}
The following table gives all the factors, with identity matrices on
the block spaces understood. Here \(L_a,R_a\) are the two
matrices following~\eqref{eq:flags}.
\[
 \begin{array}{c|ccc}
   S & P_S & (\Delta_e)_{e\ {\rm used}} & Q_S\\ \hline
   S_a & L_a & (\Sigma_e)_e & R_a\\
   S_{\rm r} & G_r & (u,v) & I\\
   S_{\rm c} & I & (u,v) & V_r\\
   S_\ell\ \text{on a row} & R_\ell & (1,\sqrt t) & I\\
   S_\ell\ \text{on a column} & I & (1,\sqrt t) & R_\ell
 \end{array}
\]
The factors \(P_S,Q_S,\Delta_e\) are invertible and uniformly bounded.
The norms of \(P_S^{-1},Q_S^{-1}\) are \(O(\ell^{-1/2})\).
Set \(c=0\) for \(S_a,S_\ell\). Then
\(\Delta_e^2\ge b\ell e^{-|c|}I\) for a fixed \(b>0\).

At row \(i\) let \(\rho_i=\sum_{e:\,i(e)=i}A_e\), and at column \(j\)
let \(\sigma_j=\sum_{e:\,j(e)=j}B_e\). Repeat these matrices on the
corresponding labels of \(S\) to form \(\rho\) and \(\sigma\).
For \(S_a\), choose bases of \(\ran L_a\) and \(\ran R_a\) grouped
by the orthogonal row and column subspaces, respectively. The factors
\(P_S,Q_S\) only mix copies of the same \(\rho_i,\sigma_j\), respectively.
By~\eqref{eq:compare},
\[
 (1+M^2)^{-1}\rho_{i(e)}\le A_e\le \rho_{i(e)}
\]
and likewise for \(B_e\). Applying the bounds for the three factors
in~\eqref{eq:factors} gives, with constants \(b_1,b_2>0\),
\[
 b_1 M^{-2}\ell^3 e^{-|c|}\rho\le X\le b_2\rho,\qquad
 b_1 M^{-2}\ell^3 e^{-|c|}\sigma\le T\le b_2\sigma.
\]
We use this comparison only after taking logarithms. Put
\(d_S=1+\log M+|\log\ell|+|c|\). Then
\begin{align}
 \hs{H SZ-S((\log A_e)Z_e)_e}&\le C' d_S|Z|,\nonumber\\
 \hs{(SZ)L-S(Z_e\log B_e)_e}&\le C' d_S|Z|.\label{eq:rel}
\end{align}
For the first inequality insert \((\log\rho)SZ\). Operator monotonicity
of \(\log\) bounds \(\op{H-\log\rho}\) by a constant times \(d_S\), and
\(\op{\log\rho_{i(e)}-\log A_e}\) by \(\log(1+M^2)\). The second
inequality follows by using \(\sigma\) on the right. No estimate of
the smallest eigenvalue of any \(A_e\) or \(B_e\) is needed.

\paragraph{Two uses of the gradient equation.}

By~\eqref{eq:grad} and~\eqref{eq:nearly}, both expressions below
equal \(\tfrac12\nabla\mathcal J_\ell(Y)\) and have norm \(\mathfrak r\).
\begin{align*}
 &\int S^*\bigl(H SY-S((\log A_e)Y_e)_e\bigr)\dd\lambda-\cost_\ell Y,\\
 &\int S^*\bigl((SY)L-S(Y_e\log B_e)_e\bigr)\dd\lambda-\cost_\ell Y .
\end{align*}
Multiply the first on the right by \(W_e\) and the second on the left
by \(N_e\), component by component. By~\eqref{eq:module} we can do this before
applying the maps. The matrix \(\cost_\ell\) commutes with these operations, since it
differs from \(\cost\) by a diagonal matrix. In the first expression
replace \(Y_eW_e\) by \(D_e\). Use~\eqref{eq:rel} on the difference as a whole since either
logarithm on its own can be large. By~\eqref{eq:chooseell} the integrated error
is bounded by
\[
 C'\ell\int d_S\dd\lambda\le \mathcal P\ell^{1-\alpha}=\mathfrak r .
\]
Here we used \(|\log\ell|\le M\) and
\(\int_{\R}|c|e^{-|c|}\dd c<\infty\).
The last terms now agree up to \(\mathfrak r\). Subtracting gives
\begin{equation}\label{eq:station}
 \left|\int S^*(\Ls_S SD-S\Om D)\dd\lambda\right|
      =\mathfrak r.
\end{equation}
The second expression, after left multiplication by \(N_e\) and pairing
with \(D\), gives
\begin{equation}\label{eq:firstpair}
 \left|\int\left(\sum_e q_e\Tr D_e^*D_e\log B_e
        -\Tr (SD)^*(SD)L\right)\dd\lambda
        +\ip{D}{\cost_\ell D}\right|=\mathfrak r.
\end{equation}

\subsection{Second variation across scaled copies}

Let \(R_0=\tfrac18\log(1/\ell)\) and \(|s|\le R_0\). Place two copies
of each block on the diagonal, with a change of scale in the second.
For \(h\in\R\) define
\begin{equation}\label{eq:trial}
 Y_e(h)=\begin{pmatrix}Y_e&hD_e\\0&e^{s/2}Y_e\end{pmatrix}.
\end{equation}
At \(h=0\) we have \(\mathcal J_\ell(Y(0))=(1+e^s)\mathcal J_\ell(Y)\)
by homogeneity and direct sums. After a permutation of rows and
columns, \(S\) takes~\eqref{eq:trial} to
\[
 V(h)=\begin{pmatrix}V&hD'\\0&e^{s/2}V\end{pmatrix},
 \qquad V=SY,\quad D'=SD=\widehat N V.
\]
The coefficient of \(h^2\) will involve the divided difference
\[
 b_s(x,y)=\frac{\phi(x)-\phi(e^sy)}{x-e^s y},
\]
with \(b_s(x,y)=1+\log x\) when \(x=e^s y\).
In eigenbases of \(X\) on the left and \(T\) on the right, \(b_s(X,T)\)
multiplies entry \(xy\) by \(b_s(x,y)\). We use the eigenvalues as indices,
counting multiplicities.

For \(z>0\) take the Schur complement of the lower diagonal block,
\begin{align}
 \log\frac{\det(zI+V(h)V(h)^*)}{\det(zI+V(0)V(0)^*)}
 &=\Tr\log(I+h^2 J_z J_z^*),\nonumber\\
 J_z&=\sqrt z\,(X+zI)^{-1/2}D'(e^sT+zI)^{-1/2}.
 \label{eq:schurdet}
\end{align}
Substitute~\eqref{eq:schurdet} into~\eqref{eq:xlogx}. The coefficient
of \(h^2|D'_{xy}|^2\) is
\[
 1+\int_0^\infty\left(\frac1{1+z}
       -\frac{z}{(x+z)(e^sy+z)}\right)\dd z=1+b_s(x,y)
\]
by partial fractions and continuity. Thus the coefficient of
\(h^2\) in \(G(V(h))\) is
\(\hs{D'}^2+\ip{D'}{b_s(X,T)D'}\). The same formula applies to
each block. The constants cancel in \(F_S\) because
\(\hs{SD}^2=\sum_e q_e\hs{D_e}^2\). Hence the coefficient of
\(h^2\) in \(-\mathcal J_\ell(Y(h))\) is
\begin{equation}\label{eq:B}
 \mathcal B_s=\int\left(\sum_e q_e\ip{D_e}{b_s(A_e,B_e)D_e}
 -\ip{SD}{b_s(X,T)SD}\right)\dd\lambda+\ip{D}{\cost_\ell D}.
\end{equation}
For fixed \(M\) and \(Y\), the spectral comparisons preceding
\eqref{eq:rel} bound \(\op{\log X}+\op{\log T}\) by
\(C_{M,Y}(1+|c|)\).
Thus the coefficients are integrable, since the divided difference
lies between \(1+\log x\) and \(1+s+\log y\).

We need a remainder uniform in \(Y\) and the block size.
For \(t\ge0\), \(0\le t-\log(1+t)\le t^2/2\), so the remainder in
\(G(V(h))\) is bounded by
\[
 \frac{h^4}{2}\int_0^\infty\Tr |J_z|^4\dd z
 \le \frac{h^4}{2}\op{\widehat N}^4 e^{-s}\Tr T .
\]
Indeed, \(\sqrt z\,(X+zI)^{-1/2}\) is a contraction. Using
\(D'=\widehat N V\), we obtain
\[
 \Tr |J_z|^4
 \le \op{\widehat N}^4\sum_y\frac{y^2}{(e^sy+z)^2},
 \qquad \int_0^\infty\frac{y^2\dd z}{(e^sy+z)^2}=e^{-s}y .
\]
The same bound holds for each individual variable. The total mass of
\(\lambda\) is \(O(\ell^{-\alpha})\), and all \(\Tr T\) are bounded.
Now set \(h=\ell^{1/4}\). Since
\(\mathcal J_\ell(Y(h))\le0\), we can use~\eqref{eq:nearly} at \(h=0\)
and divide by \(h^2\) to get
\begin{equation}\label{eq:Bbound}
 \mathcal B_s\ge-\mathcal P
 \left(\frac{(1+e^{R_0})\ell^{7/8}}{h^2}
       +h^2 e^{R_0}\ell^{-\alpha}\right)
 \ge-\mathfrak r .
\end{equation}
Indeed \(e^{R_0}=\ell^{-1/8}\), so the two terms are of orders
\(\ell^{1/4}\) and \(\ell^{3/8-\alpha}\).

\paragraph{Spectral measures.}

For an entry of \(SD\) in the two eigenbases, the number we need is
\(z=\log x-\log y\). Give this number weight \(|(SD)_{xy}|^2\), adding
the weights if several pairs give the same \(z\). This defines the
spectral measure of \(SD\) for the operator \(\Ls_S\), since \(\Ls_S\)
acts on that entry by multiplication by \(z\).

In general write \(\mu_{L,Z}\) for the measure giving weight
\(\|\Pi_z Z\|^2\) to each eigenvalue \(z\) of a self-adjoint operator \(L\).
Here \(\Pi_z\) is the spectral projection, and we take the norm in
the space on which \(L\) acts. Thus \(\int f\dd\mu_{L,Z}=\ip{Z}{f(L)Z}\).
We need the difference between the contributions from the individual
blocks and the full matrix,
\begin{equation}\label{eq:measure}
 \omega=\int\left(\mu_{\Om,(S^*S)^{1/2}D}
                    -\mu_{\Ls_S,SD}\right)\dd\lambda(S).
\end{equation}
Here \(\omega\) is a signed measure. The two measures in the
integrand have equal mass, so
\(\int\dd\omega=0\). Put \(E_S=\Ls_S SD-S\Om D\). Since \(S^*S\)
commutes with \(\Om\), the first moment is
\[
 \int z\dd\omega(z)
 =\int\bigl(\ip{SD}{S\Om D}-\ip{SD}{\Ls_S SD}\bigr)\dd\lambda
 =-\left\langle D,\int S^*E_S\dd\lambda\right\rangle .
\]
By~\eqref{eq:station} and \(|D|\le\mathcal P\), its absolute value
is \(\mathfrak r\).

To isolate the remaining term in~\eqref{eq:B}, put \(k(x)=x/(1-e^{-x})\) with \(k(0)=1\). Since
\[
 b_s(x,y)=s+\log y+k(\log x-\log y-s),
\]
the constant term \(s\) cancels by equality of the masses.
The \(\log y\) terms together with \(\ip{D}{\cost_\ell D}\) give
the expression inside the absolute value in~\eqref{eq:firstpair}.
Thus~\eqref{eq:Bbound} gives
\begin{equation}\label{eq:k}
 \int k(z-s)\dd\omega(z)\ge-\mathfrak r,
 \qquad |s|\le R_0 .
\end{equation}

We need the tail estimate
\begin{equation}\label{eq:expmoment}
 \int e^{|z|/2}\dd|\omega|(z)\le\mathcal P\ell^{-\alpha}.
\end{equation}
In the next calculation the exponential moment of order \(p\) means
\(\int e^{pz}\dd\mu_{\Ls_S,Z}(z)\). This is the sum of \((x/y)^p\)
with weights \(|Z_{xy}|^2\). At \(p=1\) and \(p=-1\) the sums are
\(\Tr XZT^{-1}Z^*\) and \(\Tr X^{-1}ZTZ^*\), respectively.
For \(D'=\widehat N V\) the first is at most \(\op{\widehat N}^2\Tr X\)
since \(VT^{-1}V^*=I\). For the second write
\[
 D'=V\widehat W+E,\qquad E=S\bigl(Y_e(W'_e-W_e)\bigr)_e,\qquad
 W'_e=Y_e^{-1}N_eY_e .
\]
The moment of \(V\widehat W\) at order \(-1\) is at most
\(\op{\widehat W}^2\Tr T\), since \(V^*X^{-1}V=I\). How large can
the contribution of \(E\) be? By~\eqref{eq:chooseell} we have \(\hs{E}\le C\ell\).
By~\eqref{eq:compat} and the polar decomposition,
\[
 W'_e=U_e^* A_e^{-1/2}N_e A_e^{1/2}U_e,
 \qquad \op{W'_e}\le\mathcal P .
\]
The middle factors in~\eqref{eq:factors} cancel, giving
\[
 V^{-1}E=(Q_S^*)^{-1}
 \left(\bigoplus_{e\ {\rm used}} I\otimes(W'_e-W_e)\right)Q_S^*.
\]
Its norm is at most \(\mathcal P\ell^{-1/2}\). Hence the moment of \(E\)
at order \(-1\) is \(\hs{V^{-1}ET^{1/2}}^2\le\mathcal P\ell^{-1}\).
At order \(-1/2\), Cauchy--Schwarz bounds it by the square root of
this estimate times \(\hs{E}\), hence by \(\mathcal P\ell^{1/2}=\mathfrak r\).

At order \(-1/2\) the moment of \(D'\) is at most twice the sum of the
moments of its two terms. The mass and the moment of order \(1\) bound
the moment of order \(1/2\).
For each individual variable, \(D_e=N_eY_e=Y_e W'_e\) gives the
two bounds at orders \(1,-1\) directly. Integrating against \(\lambda\)
proves~\eqref{eq:expmoment}.

\paragraph{Integration over the relative scale.}
The function \(k(x)-x_+=|x|/(e^{|x|}-1)\), with value one at
zero, decays exponentially at both ends. Its integral is
\(c_{\rm ker}=2\sum_{n=1}^\infty n^{-2}=\pi^2/3\), by expanding
\((e^x-1)^{-1}\) for \(x>0\). We have
\[
 \int_{-R_0}^{R_0}k(z-s)\dd s
 =\tfrac12(z+R_0)^2+c_{\rm ker}
  +O(e^{-R_0/4}e^{|z|/2}).
\]
For \(|z|\le R_0\) the positive part integrates to exactly the quadratic
term. The tails of the difference are \(O(e^{-(R_0-|z|)/2})\).
For \(|z|>R_0\) the additional error from the positive part is
\((|z|-R_0)^2/2\) in absolute value, also covered by the bound.

Integrate~\eqref{eq:k} and use~\eqref{eq:expmoment},
the preceding formula and the zeroth and first moments of \(\omega\).
The integrated error in~\eqref{eq:k} is still \(\mathfrak r\) because
\(R_0\le M\). The remaining error is bounded by
\[
 \mathcal P e^{-R_0/4}\ell^{-\alpha}
   =\mathcal P\ell^{1/32-\alpha}=\mathfrak r.
\]
Here we use \(\alpha<1/32\). It follows that
\[
 \int z^2\dd\omega(z)\ge-\mathfrak r .
\]
Substituting \(\Ls_S SD=S\Om D+E_S\) and expanding the squared
norms in the second moment of~\eqref{eq:measure} gives
\[
 \int z^2\dd\omega(z)=
  -\int\hs{E_S}^2\dd\lambda
  -2\Re\left\langle\Om D,\int S^*E_S\dd\lambda\right\rangle .
\]
Since \(z^2\le C(e^z+e^{-z})\), the individual exponential moment
estimates give \(|\Om D|\le\mathcal P\).
Equation~\eqref{eq:station} now yields
\(\int\hs{E_S}^2\dd\lambda=\mathfrak r\).

Finally \(SD=\widehat N V\) and \((\log X)V=V\log T\), so
\[
 (\log X)SD-SD\log T=[\log X,\widehat N]SY .
\]
For any one pair, keep just its term \(S_{\rm r}\) or \(S_{\rm c}\)
in the integral of the squared norm. All other terms are nonnegative.
Dividing by the fixed number \(\epsilon>0\) proves Lemma~\ref{lem:probe}.

\section{Frequency transport along links}\label{sup:freq}

We next use the two parameters of the probes to compare neighboring
blocks. Differentiation in \(r\) at zero isolates the off-diagonal
blocks. A Fourier transform in \(c\) then gives a family of unitaries.
We follow Adesso and Fang~\cite[Apps.~F.2--F.3]{AF} and keep the
estimates uniform in the block size.

For each oriented link \(f\to e\) of \(\mathcal H\), recall the
unitary \(V_{ef}\) from~\eqref{eq:Vef}. Define
\begin{equation}\label{eq:Pef}
 P_{ef}(t)=A_e^{\ii t}V_{ef}A_f^{-\ii t},\qquad t\in\R .
\end{equation}
This is unitary and \(P_{fe}(t)=P_{ef}(t)^*\). For the two parallel links in
case~(i), the link type is implicit in \(V_{ef}\) and \(P_{ef}(t)\).

\begin{lemma}\label{lem:transport}
Under the hypotheses of Lemma~\ref{lem:probe}, for each fixed \(b>0\)
we have, uniformly over \(|t|\le b\) and both orientations of every link,
\begin{equation}\label{eq:trans}
 \hs{(N_e P_{ef}(t)-P_{ef}(t)N_f)A_f^{1/2}}=\mathfrak r.
\end{equation}
The estimate is uniform over families of \(N_i,W_j\) for which
the bounds in~\eqref{eq:compat} are uniform.
\end{lemma}

\begin{proof}
Fix one choice of \(N_i,W_j\) while varying the probe parameters
\(r,c\). The estimates below use only the common bounds
in~\eqref{eq:compat} and Lemma~\ref{lem:probe}.
Let \(X(r)=(SY)(SY)^*\) and \(\mathcal D Z=(\log A_e)Z-Z\log A_f\).
Write \(\mathcal R\) for the matrix inside the norm in~\eqref{eq:probe}.
Consider the two cases
\[
 \begin{array}{c|cc}
 &\text{matrix to use}&H_r\\ \hline
 \text{row} &G_r^{-1}\mathcal R &G_r^{-1}(\log X(r))G_r\\
 \text{column} &\mathcal R V_r^{-1}&\log X(r).
 \end{array}
\]
The inverse factors are uniformly bounded. In both cases the term
with \(\Om D\) becomes block diagonal. For a row link \(N_e=N_f\), so
\(\widehat N\) commutes with \(G_r\). It follows that in both cases the
upper right block is
\[
 \bigl((H_r)_{12}N_f-N_e(H_r)_{12}\bigr)vY_f .
\]
The lower left block has the same form with the indices and weights
interchanged. Both blocks vanish at \(r=0\). Put
\(\psi(x)=x/(2\sinh(x/2))\) for \(x\ne0\) and \(\psi(0)=1\).
The derivatives are
\begin{equation}\label{eq:derivatives}
 \begin{array}{c|cc}
 & (H'_0)_{12} &(H'_0)_{21}^* \\ \hline
 \text{column} & \psi(c+\mathcal D)V_{ef}& \psi(c+\mathcal D)V_{ef}\\
 \text{row} & k(c+\mathcal D)I & k(-c-\mathcal D)I .
 \end{array}
\end{equation}
To verify the table, use eigenbases of \(A_e\) and \(A_f\) on the
left and right, respectively. For eigenvalues \(x,y\) put
\(z=c+\log x-\log y=\log(u^2x)-\log(v^2y)\).
By~\eqref{eq:diffLog}, the corresponding entry of the derivative
of \(\log X(r)\) at zero is
\[
 \frac{z}{u^2x-v^2y}\,(X'(0)_{12})_{xy},
\]
with the quotient defined by continuity at \(u^2x=v^2y\).
On a column link \((X'(0)_{12})_{xy}=uv\sqrt{xy}(V_{ef})_{xy}\),
giving the multiplier \(\psi(z)\). On a row link
\((X'(0)_{12})_{xy}=v^2 y I_{xy}\), where \(I_{xy}\) is the
change of basis entry. This gives \(k(-z)\). Conjugation by \(G_r\)
adds \(zI_{xy}\) to the upper right derivative only, and
\(k(-z)+z=k(z)\).

\paragraph{A uniform error bound.}
The estimate in Lemma~\ref{lem:probe} is an integral over \(r\).
To pass to the derivative, fix \(B>0\) and set \(L=B\log M\).
For \(|c|\le L\) the coefficients of \(r,r^2\) in
\[
 X(0)^{-1/2}(X(r)-X(0))X(0)^{-1/2}
\]
are bounded in operator norm by a polynomial in \(M\) depending on \(B\).
Indeed, for a column link the upper right coefficient of \(r\)
is \(V_{ef}\) and the quadratic term vanishes. For a row link
that coefficient is \(C=(v/u)A_e^{-1/2}A_f^{1/2}\), and the only
quadratic term is \(CC^*\) in the upper left block.
Use~\eqref{eq:compare} and \(v/u=e^{-c/2}\).

For \(X_0>0\) and Hermitian \(\Delta\), put
\(T=X_0^{-1/2}\Delta X_0^{-1/2}\). If \(\op{T}\le1/2\), then
\begin{align*}
 \op{D\log_{X_0}(\Delta)}&\le\op{T},\\
 \op{\log(X_0+\Delta)-\log X_0-D\log_{X_0}(\Delta)}
   &\le 2\op{T}^2 .
\end{align*}
To see this, put \(C_z=X_0^{1/2}(X_0+zI)^{-1/2}\) and \(W_z=C_zTC_z\).
Expand the resolvent in the integral for the logarithm using
\[
 (I+W_z)^{-1}= I-W_z+W_z(I+W_z)^{-1}W_z .
\]
The last term lies between zero and \(2W_z^2\le2\op{T}^2 C_z^2\),
and \(-\op{T} C_z^2\le W_z\le\op{T} C_z^2\). Multiplying on both sides by
\((X_0+zI)^{-1/2}\) and integrating gives the bounds since
\(\int_0^\infty X_0(X_0+zI)^{-2}\dd z=I\).

In the row case \(G_r^{-1}(\log X(0))G_r\) is affine in \(r\)
because \(\log X(0)\) is block diagonal. The remaining terms of
the conjugation involve only \(\log X(r)-\log X(0)\), to which
the two bounds above apply. Thus for some fixed \(j_0=j_0(B)\),
\[
 \op{H_r-H_0-rH'_0}\le r^2\mathcal P_B
 \qquad (0\le r\le M^{-j_0},\quad |c|\le L).
\]
Here and below \(\mathcal P_B\) denotes a polynomial bound that
may depend on \(B\).

Put \(\delta=M^{-j}\) with \(j>j_0\) and average over
\(\delta\le r\le2\delta\) after division by \(r\). In the upper right block
write \(Z(c)=(H'_0)_{12}\). Since \(Y_f=A_f^{1/2}U_f\) and
\(v^{-1}\le\mathcal P_B\), this gives
\begin{align*}
 &\int_{-L}^{L}\hs{(N_eZ(c)-Z(c)N_f)A_f^{1/2}}\dd c\\
 &\qquad\le\mathcal P_B\left[
 \delta+\delta^{-3/2}
 \left(\int_{-L}^{L}\int_\delta^{2\delta}
           \hs{\mathcal R}^2 e^{-|c|}\dd r\dd c\right)^{1/2}\right] .
\end{align*}
The power \(\delta^{-3/2}\) comes from Cauchy--Schwarz and
\(\delta^{-1}(\int_\delta^{2\delta}r^{-2}\dd r)^{1/2}\).
The polynomial absorbs \(e^L=M^B\), and its degree is independent
of \(j\). For each desired error \(O(M^{-q})\), choose
\(j>\max\{j_0,q+\deg\mathcal P_B\}\). At this fixed \(j\),
Lemma~\ref{lem:probe} controls the second term even after
multiplication by \(\delta^{-3/2}=M^{3j/2}\). This gives
\begin{equation}\label{eq:smallcomm}
 \int_{-L}^L\hs{(N_e Z(c)-Z(c)N_f)A_f^{1/2}}\dd c=\mathfrak r .
\end{equation}
The lower left block gives~\eqref{eq:smallcomm} with \(Z(c)=(H'_0)_{21}\)
and \(e,f\) interchanged. The adjoint in the table applies only to that
block. There is no assumption that \(N_e\) or \(N_f\) is Hermitian.

\paragraph{Fourier transform in \(c\).}
With \(\widehat f(t)=\int_{\R} e^{-\ii tc}f(c)\dd c\), we have
\begin{equation}\label{eq:mult}
 \widehat\psi(t)=\frac{\pi^2}{\cosh^2(\pi t)},\qquad
 \widehat{k''}(t)=\left(\frac{\pi t}{\sinh(\pi t)}\right)^2 .
\end{equation}
Here is a short verification. Put \(f(x)=e^{x/2}/(1+e^x)\) and
\(F(x)=e^x/(1+e^x)\). Substitution of \(u=e^y\) gives
\[
 (f*f)(x)=e^{x/2}\int_0^\infty\frac{\dd u}{(1+u)(u+e^x)}
 =\psi(x),\qquad
 \int_{\R}F(y+x)(1-F(y))\dd y=k(x).
\]
Differentiate the second identity twice and integrate by parts once.
As \(F'\) is even, \(k''=F'*F'\). Euler's beta integral gives
\(\widehat f(t)=\Gamma(1/2-\ii t)\Gamma(1/2+\ii t)\) and
\(\widehat{F'}(t)=\Gamma(1-\ii t)\Gamma(1+\ii t)\).
The reflection identity gives~\eqref{eq:mult}, including the limits
at zero.

Choose \(0\le\chi_L\le1\) smooth, equal to one on
\([-L+1,L-1]\) and supported on \([-L,L]\). Translate fixed
transition functions so that the first two derivatives are
bounded independently of \(L\). Put \(g_t(c)=\chi_L(c)e^{-\ii tc}\).
By the triangle inequality and~\eqref{eq:smallcomm},
\[
 \hs{\int_{\R} w(c)\bigl(N_e Z(c)-Z(c)N_f\bigr)A_f^{1/2}\dd c}
     =\mathfrak r
\]
for \(w=g_t\) and for \(w=g_t''\), uniformly on \(|t|\le b\).
On a column link use \(g_t\). On a row link use \(g_t''\) and
integrate each matrix entry by parts twice, moving both derivatives
to \(k\). Since \(k(x)-k(-x)=x\), the function \(k''\) is even.

We must still bound the error from the cutoff. By~\eqref{eq:compare},
\begin{equation}\label{eq:weightedV}
 \op{A_e^{\pm1/2} V_{ef} A_f^{\mp1/2}}\le M .
\end{equation}
In the mixed eigenbases the weights \(y|(V_{ef})_{xy}|^2\) have
polynomially bounded moments of \(x/y\) and \(y/x\). The first sum is
\(\Tr A_e\). For the second use
\(\hs{A_e^{-1/2}V_{ef}A_f}^2\le M^2\Tr A_f\).
For \(f_0=\psi\) or \(k''\) we have \(|f_0(x)|\le C e^{-|x|/4}\).
Since \(e^{|\log(x/y)|/2}\le x/y+y/x\), squaring the entries gives
\[
 \hs{(f_0(c+\mathcal D)V_{ef})A_f^{1/2}}
 \le\mathcal P e^{-|c|/4}.
\]
Insertion of \(N_e\) on the left or \(N_f\) before \(A_f^{1/2}\) costs
only a polynomial by~\eqref{eq:compat}. Indeed, for the right
factor use \(N_f A_f^{1/2}=A_f^{1/2}(A_f^{-1/2}N_f A_f^{1/2})\).
Thus the integral lost by using \(\chi_L\) is bounded in the
weighted Hilbert--Schmidt norm above by
\(\mathcal P_{\rm tail}e^{-L/4}\), with degree independent of \(B\).
For a target \(O(M^{-q})\) we first take
\(B/4>q+\deg\mathcal P_{\rm tail}\), then choose \(j\) as above
for this \(B\). This removes the cutoff with error \(\mathfrak r\).

We can now integrate over all \(c\). Entry by entry, we get
\[
 \int_{\R}e^{-\ii tc} f_0(c+\mathcal D)V_{ef}\dd c
     =\widehat f_0(t)\,A_e^{\ii t}V_{ef}A_f^{-\ii t}.
\]
Inserting this integral into the commutator estimate gives
\[
 |\widehat f_0(t)|\,
 \hs{(N_eP_{ef}(t)-P_{ef}(t)N_f)A_f^{1/2}}=\mathfrak r .
\]
For the reverse link, use the lower left block in~\eqref{eq:derivatives}.
With \(e,f\) interchanged, its kernel has \(-c\) in place of \(c\).
Changing \(c\) to \(-c\) in the integral therefore replaces \(t\)
by \(-t\), which ranges over the same interval.
Both multipliers in~\eqref{eq:mult} are bounded away from zero on
\([-b,b]\). Dividing by the corresponding multiplier proves
\eqref{eq:trans} in both directions.
\end{proof}

\section{Single-cycle commutation and simultaneous diagonalization}\label{sup:diag}

We now apply Lemma~\ref{lem:transport} along paths. The key point
is that one column link can be removed from \(\mathcal H\) to leave
a tree. Its removal leaves just one equation to check after solving
the compatibility equations on the tree. This allows us to use
the same estimate twice, as in Adesso and
Fang~\cite[Apps.~F.4--F.5]{AF}.

\subsection{Unitary loops and two uses of the cycle}

Follow a path in \(\mathcal H\) from \(f\) to \(e\), multiplying the
unitaries~\eqref{eq:Pef} in the order of composition. Each link can
have its own frequency. For instance the path \(f\to g\to e\) gives
\(P_{eg}(t_2)P_{gf}(t_1)\). A path that ends where it began gives
a \emph{unitary loop}. We will prove that any two such loops at the
same vertex almost commute.

Keep the path lengths and the frequency bounds fixed as \(M\to\infty\).
For a path product \(P\) of length \(l\), condition~\eqref{eq:compat} implies
\begin{equation}\label{eq:pathest}
 \op{A_e^{\pm1/2}P A_f^{\mp1/2}}\le M^l,\qquad
 \hs{(N_eP-PN_f)A_f^{1/2}}=\mathfrak r
\end{equation}
by repeated use of~\eqref{eq:weightedV} and Lemma~\ref{lem:transport}.
For example, write \(P=P_2 P_1\) with intermediate vertex \(g\). Then
\begin{align*}
 (N_eP-PN_f)A_f^{1/2}
  ={}&(N_eP_2-P_2N_g)A_g^{1/2}\,(A_g^{-1/2}P_1A_f^{1/2})\\
     &+P_2(N_gP_1-P_1N_f)A_f^{1/2}.
\end{align*}
The first bound in~\eqref{eq:pathest} controls the factor in parentheses
on the right of the first line. This proves the second bound by induction.

\paragraph{Choosing the row and column matrices.}
We return to~\eqref{eq:compat}. If \(e,f\) share a row,
we need \(N_e=N_f\). If they share a column, we would like
\(Y_e^{-1}N_eY_e=Y_f^{-1}N_fY_f\). Both equations take the form
\(N_e=T_{ef}N_f T_{ef}^{-1}\) with
\[
 T_{ef}=\begin{cases}
 I & \text{on a row link},\\
 Y_eY_f^{-1}&\text{on a column link}.
 \end{cases}
\]
These matrices are invertible, and \(T_{fe}=T_{ef}^{-1}\). In either
direction
\[
 \op{T_{ef}}\le M,\qquad \op{A_e^{-1/2}T_{ef}A_f^{1/2}}\le M .
\]
For a column link the first bound follows from \(B_e\le M^2B_f\)
and the second matrix is \(U_eU_f^*\). For a row link use~\eqref{eq:compare}.

Remove one column link \(f\to e\) from \(\mathcal H\) and fix an arbitrary
root \(o\) in the remaining tree. Write \(T_g\) for the product of the
invertible matrices along the unique tree path from \(o\) to \(g\),
with \(T_o=I\). The two routes to \(e\), one directly along the tree and the other via
\(f\), differ by one matrix at the root,
\begin{equation}\label{eq:cycleB}
 B=T_e^{-1}T_{ef}T_f .
\end{equation}
Choose \(N\) at the root and set \(N_g=T_g N T_g^{-1}\). This solves all
the equations on the tree. The two routes to \(e\) give the same value
precisely when \(NB=BN\). We only need an approximate equality. We claim
that the bounds
\begin{equation}\label{eq:single}
 \op{N}+\op{A_o^{-1/2}N A_o^{1/2}}\le\mathcal P,\qquad
             \hs{[N,B]A_o^{1/2}}=\mathfrak r
\end{equation}
suffice for~\eqref{eq:compat}. Indeed all row links belong to the tree,
so the \(N_g\) agree on each row. On every column link in the tree,
\(Y_g^{-1}N_gY_g\) agrees at the two ends and defines the corresponding
\(W_j\). All three norm bounds in~\eqref{eq:compat} follow by multiplying
the path bounds, since
\(\op{Y_g^{-1}N_gY_g}=\op{A_g^{-1/2}N_g A_g^{1/2}}\).
For the remaining column use \(W_{j(f)}=Y_f^{-1}N_fY_f\). The only
possible error is
\[
 N_eY_e-Y_eY_f^{-1}N_fY_f=T_e[N,B]T_f^{-1}Y_f .
\]
Insert \(A_o^{1/2}A_o^{-1/2}\) after \([N,B]\). The right factor
\(A_o^{-1/2}T_f^{-1}Y_f=A_o^{-1/2}T_f^{-1}A_f^{1/2}U_f\) has polynomially
bounded norm. By~\eqref{eq:single} the error has Hilbert--Schmidt norm
\(\mathfrak r\), as claimed.

\paragraph{First use of the cycle.}
Choose \(N=B\). Its two norm bounds follow from its definition as an
invertible path product, and \([B,B]=0\). By~\eqref{eq:pathest},
every unitary loop \(P\) at \(o\) satisfies
\(\hs{[B,P]A_o^{1/2}}=\mathfrak r\).

\paragraph{Second use of the cycle.}
Now take \(N=P\). The path bound in~\eqref{eq:pathest} gives
the two norm bounds in~\eqref{eq:single}, and the first use of the
cycle gives the commutator bound. Thus the resulting row and column
matrices satisfy~\eqref{eq:compat} uniformly for loops \(P\) of
bounded length and bounded frequencies. By the uniformity in
Lemma~\ref{lem:transport}, we may use~\eqref{eq:pathest} for
a second loop \(Q\) at \(o\) even when \(P\) depends on \(M\)
and on the frequencies chosen along its path. For all such \(P,Q\) we obtain
\begin{equation}\label{eq:loopcomm}
 \hs{[P,Q]A_o^{1/2}}=\mathfrak r .
\end{equation}
The argument works with any root. It uses that there is just one
matrix in~\eqref{eq:cycleB}. With several omitted links, taking one
of their matrices for \(N\) need not satisfy the other commutator
conditions.

\paragraph{Commutation with the square root.}
Fix a loop \(P\) and set \(A=A_o\). We will show that \(P\) almost
commutes with \(A^{1/2}\). For the second loop in~\eqref{eq:loopcomm},
follow the path of \(P\) backwards and add \(s\) to every frequency. The extra powers at intermediate vertices cancel,
so the new loop is \(Q=A^{\ii s}P^*A^{-\ii s}\). For \(|s|\le1\), \eqref{eq:loopcomm}
and Cauchy--Schwarz give, in an eigenbasis of \(A\),
\[
 F(s)=\Tr(A[P,Q])=
 \sum_{x,y}(x-y)|P_{xy}|^2 e^{-\ii s\log(x/y)}=\mathfrak r .
\]
To bound the second derivative, use
\(\log^2 u\le C(u+u^{-1})\) with the weights \((x+y)|P_{xy}|^2\).
The two cross terms have sums \(\hs{A P A^{-1/2}}^2\) and
\(\hs{A^{-1/2}P A}^2\), controlled by~\eqref{eq:pathest} and \(\Tr A\).
Thus \(|F''(s)|\le\mathcal P\). Taylor's formula with step
\(M^{-j}\) gives
\(|F'(0)|\le M^j\mathfrak r+M^{-j}\mathcal P\) for any fixed \(j>0\),
with \(\mathcal P\) independent of \(j\). This gives \(F'(0)=\mathfrak r\).
Differentiating at zero makes all terms have the same sign,
\[
 \ii F'(0)=\sum_{x,y}(x-y)\log(x/y)|P_{xy}|^2
 \ \ge\ 4\sum_{x,y}(\sqrt x-\sqrt y)^2 |P_{xy}|^2.
\]
For \(x\ge y\) the scalar inequality follows from
\(\log t\ge2(t-1)/(t+1)\) at \(t=\sqrt{x/y}\ge1\), by differentiation.
Interchange \(x,y\) otherwise. We conclude that
\begin{equation}\label{eq:commroot}
                 \hs{[P,A^{1/2}]}=\mathfrak r .
\end{equation}

\paragraph{Choosing local bases.}
We pass to common coordinates as in~\cite[App.~G.1]{AF}. Two
different trees enter here. First delete one edge \(e_*\) from the
bipartite graph in Fig.~\ref{fig:cycle}. Choose bases along this
tree so that \(U_e=I\) in \(Y_e=A_e^{1/2}U_e\) for every tree edge.
Each new vertex is reached along just one edge, so its basis can
always be chosen in this way. Write \(U=U_{e_*}\).
Under \(Y_e\mapsto L_{i(e)}Y_eR_{j(e)}^*\), with one unitary per
row and column, the objective \(J\) is unchanged. Indeed each
map \(S\) in~\eqref{eq:reg} respects these row and column actions,
and the only nonzero off-diagonal entries of \(\cost\) couple
blocks sharing both endpoints. Moreover,
\[
 A_e\mapsto L_{i(e)}A_e L_{i(e)}^*,\qquad
 P_{ef}(t)\mapsto L_{i(e)}P_{ef}(t)L_{i(f)}^* .
\]
Thus~\eqref{eq:compare} and~\eqref{eq:commroot} still hold.

Next, in the link graph \(\mathcal H\), delete the column link
incident to the vertex \(e_*\). On the resulting tree all
transitions \(V_{gh}\) are the identity. The deleted link carries
\(U\) in one direction and \(U^*\) in the other.

Set \(H_e=A_e^{1/2}\). Traversing the full cycle at frequency zero
from any \(f\) gives \(U\) in one orientation. To compare \(A_e\)
with \(H_f\), start at \(f\), follow the tree path to \(e\) at
frequency \(t\), and return along that path at frequency zero.
In the outward product the intermediate powers cancel. The return
product is the identity. Hence the loop at \(f\) has
\[
 P=A_e^{\ii t}A_f^{-\ii t},\qquad
 [P,H_f]=[A_e^{\ii t},H_f]A_f^{-\ii t}.
\]
Apply~\eqref{eq:commroot} at \(f\) to these two loops. Together
with~\eqref{eq:compare} along the tree this gives, for \(l\) twice
the diameter of the tree,
\begin{align}
 M^{-l}A_o &\le A_e \le M^l A_o,\label{eq:globalcomp}\\
 \hs{[U,H_f]}+\sup_{|t|\le 1}\hs{[A_e^{\ii t},H_f]} &=\mathfrak r
 \qquad\text{for all }e,f.\label{eq:globalcomm}
\end{align}

For eigenvalues \(x,y\) of \(A_e\), integration of the square of the last
bound gives
\begin{equation}\label{eq:logbins}
 \sum_{x,y}\min\{1,\log^2(x/y)\}|(H_f)_{xy}|^2=\mathfrak r,
\end{equation}
since \(\int_{-1}^1|e^{\ii tv}-1|^2\dd t=4(1-\sin v/v)\).
This function is positive off zero, behaves as \(2v^2/3\) at zero and
tends to four at infinity. Thus it bounds a positive constant times
\(\min(1,v^2)\) from below. We can now write \([H_e,H_f]=H_e Z+ZH_e\)
with
\[
 Z_{xy}=\frac{\sqrt x-\sqrt y}{\sqrt x+\sqrt y}\,(H_f)_{xy}
  =\tanh\bigl(\tfrac14\log(x/y)\bigr)(H_f)_{xy}.
\]
By~\eqref{eq:logbins}, \(\hs{Z}=\mathfrak r\). Hence
\begin{equation}\label{eq:tracecomm}
 \trn{[H_e,H_f]}=\trn{H_eZ+ZH_e}\le2\hs{H_e}\hs{Z}=\mathfrak r .
\end{equation}

\subsection{Log-scale binning and simultaneous diagonalization}

A small absolute error in each eigenvalue can add up to a large
Hilbert--Schmidt error when the block size grows. A
relative error of at most \(\delta\) in each eigenvalue of \(H_o\) costs
at most \(\delta\hs{H_o}\) in that norm. We first group eigenvalues of
\(A_o=H_o^2\) by relative size, then change the scale in each group.
We use the weighted trace argument of Adesso and
Fang~\cite[Apps.~G.2--G.4]{AF}. For the corresponding approximation
problem in normalized Hilbert--Schmidt norm, see
Glebsky~\cite{Glebsky}.

\paragraph{Grouping eigenvalues by their ratios.}
Choose \(\theta\) uniformly in \([0,\Delta)\) with \(\Delta=M^{-1}\).
Group the eigenvalues of \(\log A_o\) in intervals
\([\theta+j\Delta,\theta+(j+1)\Delta)\), \(j\in\mathbb Z\).
For each nonempty interval let \(\Pi_j\) be its spectral projection and
set \(s_j=\exp((\theta+j\Delta)/2)\). Write
\[
 D=\sum_j s_j\Pi_j,\qquad
 \sE(X)=\sum_j\Pi_j X\Pi_j,\qquad D\le H_o\le e^{\Delta/2}D .
\]
Two eigenvalues \(x,y\) of \(A_o\) are separated with probability
\(\min(1,M|\log(x/y)|)\). By~\eqref{eq:logbins} and Cauchy--Schwarz,
\[
 \mathbb E\,\hs{H_e-\sE(H_e)}^2\le
 M\hs{H_e}\left(\sum_{x,y}\min(1,\log^2(x/y))|(H_e)_{xy}|^2\right)^{1/2}
 =\mathfrak r .
\]
For \(U\) use the elementary bound
\[
 (x+y)\min(1,\log^2(x/y))\le C(\sqrt x-\sqrt y)^2 .
\]
After division by \(x+y\) this follows from the expansion at \(x/y=1\)
and the positive limits of the right-hand ratio at zero and infinity.
The preceding argument with weights \((x+y)|U_{xy}|^2\) of total mass
\(2\Tr A_o\) and~\eqref{eq:globalcomm} yields
\[
 \mathbb E\left(\hs{(U-\sE(U))H_o}^2+
                \hs{H_o(U-\sE(U))}^2\right)=\mathfrak r .
\]
Choose one translation for which the sum of all errors is at most
its expectation. Put \(V=\sE(U)\). By~\eqref{eq:globalcomp} and
\[
 H_e^2=A_e\le M^l A_o,\qquad
 \sE(H_e)^2\le\sE(A_e)\le M^l A_o ,
\]
either occurrence of \(H_o\) in the last estimate can be replaced by
\(H_e\) or \(\sE(H_e)\) at polynomial cost. The inequality
\(\sE(H_e)^2\le\sE(A_e)\) follows by compressing a square. For example,
\[
 \hs{H_e(U-V)}\le M^{l/2}\hs{H_o(U-V)}=\mathfrak r .
\]

\paragraph{The weighted trace.}
Within interval \(j\) we will divide by \(s_j\). To keep track of what
the errors mean before this division, give the trace on that block
weight \(s_j^2\). Thus for block diagonal matrices we use
\[
 \tau(X)=\Tr D^2X=\sum_j s_j^2\Tr(\Pi_j X\Pi_j),\qquad
 \tau(I)\le\Tr A_o .
\]
Since \(D\) is scalar on each block, \(\tau(XY)=\tau(YX)\). Write
\(\|X\|_{p,\tau}=\tau(|X|^p)^{1/p}\). Set
\[
 Z_e=D^{-1}\sE(H_e).
\]
These are Hermitian and have operator norms bounded by \(\mathcal P\)
by~\eqref{eq:globalcomp}, and \(\op{V}\le1\). We claim
\[
 \|[Z_e,Z_f]\|_{1,\tau}
 +\|[Z_e,V]\|_{2,\tau}
 +\|[V,V^*]\|_{1,\tau}=\mathfrak r .
\]
For the first term \(D^2\) cancels the two inverse factors, leaving
\(\trn{[\sE(H_e),\sE(H_f)]}\). Apply~\eqref{eq:tracecomm} and bound
the change by the Hilbert--Schmidt errors times the bounded
Hilbert--Schmidt norms. For the second term one obtains
\(\hs{[\sE(H_e),V]}\). Use the identity
\[
 [\sE(H_e),V]=[H_e,U]+[\sE(H_e)-H_e,V]+[H_e,V-U]
\]
and apply~\eqref{eq:globalcomm}, the bound on the off-diagonal
part of \(H_e\), and the two weighted bounds on \(U-V\). Finally \(I-V^*V\) and \(I-VV^*\) are positive and
\[
 \tau(I-V^*V)=\hs{(U-V)D}^2,\qquad
 \tau(I-VV^*)=\hs{D(U-V)}^2 .
\]
These equalities follow from orthogonality of diagonal and off-diagonal
blocks. This proves all three bounds. By
\(\|T\|_{2,\tau}^2\le\op{T}\|T\|_{1,\tau}\) all the commutators are also
\(\mathfrak r\) in weighted two-norm. In particular the finite family
\(Z_e,\Re V,\Im V\) has pairwise commutators of this size, using
\(\Re V=(V+V^*)/2\) and \(\Im V=(V-V^*)/(2\ii)\).

\paragraph{A common diagonal basis.}
We follow the successive partitions of~\cite[App.~G.4]{AF}.
Choose \(d\ge0\) such that the operator norms of all matrices in
the family are \(O(M^d)\), and fix an integer \(k>d+2\).
Take the first Hermitian matrix \(Z\) in the family. Within
each block partition its spectrum using a uniformly shifted grid
of width \(M^{-k}\). For any remaining matrix \(T\), the expected
squared weighted two-norm of the entries between distinct intervals
is at most
\[
 M^k\|[Z,T]\|_{2,\tau}\,\|T\|_{2,\tau}=\mathfrak r .
\]
Indeed the separation probability for eigenvalues \(x,y\) is at
most \(M^k|x-y|\), so the estimate follows by Cauchy--Schwarz
in an eigenbasis of \(Z\) within each block and across the blocks.
Choose a shift controlling the sum of all these errors. On each
interval replace \(Z\) by the midpoint. This costs \(O(M^{-k})\)
in weighted two-norm since \(\tau(I)\le\Tr A_o\).

For the remaining matrices delete only the entries between different
intervals. This compression does not increase operator norms and
changes each remaining matrix by \(\mathfrak r\) in weighted
two-norm. Their mutual commutators still have weighted two-norm
\(\mathfrak r\), since multiplication by any of these matrices
costs at most \(O(M^d)\). The rounded \(Z\) is scalar on each
refined block. Repeat the procedure for the remaining matrices
inside these blocks. After a fixed number of steps, recombine the
approximations to \(\Re V,\Im V\) to obtain \(V'\). The matrices
\(Z'_e,V'\) are diagonal in a common basis respecting \(\{\Pi_j\}\),
and
\[
 \|Z_e-Z'_e\|_{2,\tau}+\|V-V'\|_{2,\tau}
 \le O(M^{-k})+\mathfrak r .
\]
The approximants have operator norms \(O(M^d)\). In particular,
\begin{align*}
 \|Z_eV-Z'_eV'\|_{2,\tau}
 &\le \op{V}\|Z_e-Z'_e\|_{2,\tau}
       +\op{Z'_e}\|V-V'\|_{2,\tau}\\
 &\le O(M^{d-k})+\mathfrak r=o(1).
\end{align*}

For each tree edge of Fig.~\ref{fig:cycle} set \(Y'_e=D Z'_e\).
On the one remaining edge set \(Y'_{e_*}=D Z'_{e_*}V'\).
Since \(D\) acts as a scalar on each block, all these matrices are
diagonal in the same basis. Multiplication by \(D\) converts the
weighted two-norm to Hilbert--Schmidt norm. On a tree edge use
\(Y_e=H_e\), \(\sE(H_e)=D Z_e\), and
\(\hs{H_e-\sE(H_e)}=\mathfrak r\). On the remaining edge
\(e=e_*\), use \(Y_e=H_eU\) and
\[
 \hs{Y_e-DZ_e V}
 \le\hs{H_e(U-V)}+\hs{(H_e-\sE(H_e))V}=\mathfrak r.
\]
Combining these estimates with the bound on \(Z_eV-Z'_eV'\) gives
\(|Y-Y'|=o(1)\).

\subsection{Completion of the proof of Lemma~\ref{lem:scalar}}

Before the changes of bases, \(Y\) differed from the maximizer
\(Y^0\) by \(\mathfrak r\) and \(c_*-e^{-M}<J(Y^0)\le c_*\).
The local changes of bases preserve \(J\) and the tuple norm.
By~\eqref{eq:compare} and the dimension-independent uniform
continuity of \(J\) on fixed balls established in
Section~\ref{sup:var}.1, we have \(|Y'|^2=1+o(1)\)
and \(J(Y')=c_*+o(1)\).
Let \(z_j\) be the tuple of the \(j\)th diagonal entries of \(Y'\).
Unitary invariance, direct sums and homogeneity give
\[
 J(Y')=\sum_j J(z_j)
 \le\sum_j |z_j|^2\max_{|z|=1}J(z)
 = |Y'|^2 c_1 ,
\]
where \(J(0)=0\). Letting \(M\to\infty\) gives \(c_*\le c_1\).
The reverse inequality follows from the definition of \(c_*\).

For \(0<a<1/2\) and \(0<\epsilon\le1\) set
\[
 \delta_{a,\epsilon}
 =\sup_{n\ge1}\ \sup_{|Y|=1,\ Y_e\in\C^{n\times n}}
               |J(Y)-J_0(Y)|.
\]
By~\eqref{eq:close} this tends to zero as \(a,\epsilon\downarrow0\).
For any unit tuple \(Y\), padded with zeros if necessary, we have
\[
 J_0(Y)\le J(Y)+\delta_{a,\epsilon}
 \le\max_{|z|=1}J(z)+\delta_{a,\epsilon}
 \le\max_{|z|=1}J_0(z)+2\delta_{a,\epsilon}.
\]
Letting \(a,\epsilon\downarrow0\) proves Lemma~\ref{lem:scalar}.
Sections~\ref{sup:reduction} and~\ref{sup:structure} now give both
parts of Theorem~\ref{thm:main}.\hfill\(\square\)

\end{document}